\documentclass[preprint,12pt]{elsarticle}
\usepackage{amsmath,amssymb,bm,booktabs,longtable,tabularx,array,multirow}
\usepackage{graphicx,xcolor,microtype,placeins,etoolbox,flafter,needspace}
\usepackage{algorithm,algpseudocode,siunitx,capt-of}
\newcolumntype{L}[1]{>{\raggedright\arraybackslash}p{#1}}
\newcolumntype{Y}{>{\raggedright\arraybackslash}X}
\newenvironment{apptable}{\par\addvspace{8pt}\noindent\begin{minipage}{\linewidth}\centering\small}{\end{minipage}\par\addvspace{8pt}}

\newcommand{\numhead}[1]{\multicolumn{1}{c}{#1}}
\newcommand{\numdash}{\multicolumn{1}{c}{\textemdash}}
\algrenewcommand\algorithmicrequire{\textbf{Input:}}
\algrenewcommand\algorithmicensure{\textbf{Output:}}
\usepackage[hidelinks]{hyperref}
\biboptions{numbers,sort&compress}
\journal{Computer Physics Communications}
\hypersetup{pdfauthor={Zhenyu Zou, Yufeng Wei, Chun Chen}}



\newcommand{\AcceptedCount}{68}

\newcommand{\PairedSpeedup}{5.05}
\newcommand{\PairedCostRatio}{0.923}
\newcommand{\GroupPairedRatio}{1.169}

\begin{document}
\begin{frontmatter}
\title{A Species-Space Parallel Algorithm for Multi-Species Plasma Fluid Simulations}
\author[cumae]{Zhenyu Zou}
\author[ust]{Yufeng Wei\corref{cor}}
\ead{yweibe@connect.ust.hk}
\author[cumae]{Chun Chen\corref{cor}}
\ead{chunchen@mae.cuhk.edu.hk}
\cortext[cor]{Corresponding authors.}
\address[cumae]{Department of Mechanical and Automation Engineering, The Chinese University of Hong Kong, Shatin, Hong Kong SAR, China}
\address[ust]{Department of Mathematics, The Hong Kong University of Science and Technology, Hong Kong SAR, China}
\begin{abstract}
Plasma simulations are essential for understanding
discharge behavior and optimizing semiconductor
manufacturing processes.
Fast simulations enable efficient exploration of
operating conditions and process optimization.
However, sequential species equations limit further
acceleration of multi-species fluid simulations
when spatial scaling saturates. We propose a species-space Message Passing
Interface (MPI) algorithm that combines spatial
decomposition with concurrent species transport.
The algorithm preserves the original discrete update,
with theoretical equivalence established under identical
numerical conditions and exact equation solutions in
exact arithmetic.
Workload, critical-path and communication models are
developed to analyze parallel performance.
An 11-species, 38-reaction Ar/O$_2$ model shows relative
differences of order $10^{-9}$ in electron density,
potential and electron temperature.
Passive neutrals are added to isolate transport workload
from reactive chemistry.
For the 267-species workload, median paired speedups
reach 5.05 and 4.79 with successive over-relaxation (SOR)
and incomplete LU (ILU) preconditioning, relative to
their respective fastest tested spatial-only configurations.
The corresponding rank-seconds ratios are 0.923 and 2.922.
Shorter equation chains reduce maximum cumulative neutral
service time by a factor of 7.39 despite higher
per-equation cost.
At fixed rank count, group redistribution reduces
wall-clock time by 14.5\%.
Species-space parallelism thus provides an additional
parallel dimension beyond spatial scaling limits.
\end{abstract}
\begin{keyword}
Species-space parallelization \sep
MPI \sep
Plasma fluid simulation \sep
Dependency-preserving scheduling \sep
Parallel scalability
\end{keyword}
\end{frontmatter}

% BEGIN SECTION: 01_introduction.tex
\section{Introduction}\label{sec:introduction}

Advanced semiconductor manufacturing increasingly relies on plasma
processing to fabricate high-aspect-ratio features, complex material
stacks and three-dimensional device structures
\cite{donnelly2013,oehrlein2024,adamovich2022}.
These applications impose stringent requirements on etch profiles,
material selectivity and process uniformity.
Capacitively coupled plasmas (CCPs) are widely used in etching
and deposition, where operating conditions regulate ion energies
and particle fluxes \cite{lee2005,bi2011,lafleur2012}.
Accurate process modeling requires consideration of multiple plasma
species, including ions, radicals and excited species, whose generation,
transport and surface interactions influence the processing results.
For example, fluorocarbon chemistry governs reactive species production
and surface fluxes in dielectric etching \cite{vasenkov2004}, while
competing reaction pathways influence material selectivity in multilayer
gate-stack and selective Si$_3$N$_4$/SiO$_2$ etching
\cite{shoeb2009,volynets2020}.
Excited and metastable species can further modify electron heating,
dissociation and electronegativity \cite{proto2018}.
Multidimensional simulations of gas mixtures such as CF$_4$/O$_2$
and N$_2$/Ar have demonstrated the importance of species transport
and plasma uniformity \cite{zhang2015cf4o2,liang2016n2ar}.
Ion and reactive neutral fluxes from reactor-scale plasma simulations
also provide inputs for feature-scale etching and surface evolution
models \cite{filipovic2024multiscale,reiter2025viennaps}.
Multi-species plasma simulations therefore play an important role
in understanding discharge mechanisms, reactor design and process
optimization \cite{kushner2009,huang2019}.
Process optimization often requires repeated simulations over a wide
range of operating conditions, making computational efficiency
particularly important for multi-species plasma modeling.

Plasma simulations commonly employ global, particle-in-cell/Monte
Carlo collision (PIC/MCC), and fluid models.
Global models provide computationally efficient descriptions of
particle and energy balances \cite{hurlbatt2017,ashida1995}, while
kinetic models based on PIC/MCC and related particle methods
resolve particle kinetics, energy distributions and interactions
between charged and neutral species
\cite{georgieva2003,verboncoeur2005,lim2026thruster}.
Fluid models offer a balance between spatial resolution and
computational cost \cite{boeuf1995,alves2012}, enabling studies of metastable
effects, transient discharge behavior and radial uniformity
\cite{lymberopoulos1993,zhang2012a,zhang2012b}.
However, the computational cost of spatially resolved fluid
simulations increases with the number of transported species,
as each species requires equation assembly, a linear solve and
a density update.
Moreover, RF plasma simulations typically require
many time steps to reach a periodic steady state,
further increasing the overall computational cost.

To reduce these computational costs, various acceleration strategies
have been developed through numerical methods, parallel computing
and machine learning.
Fast fluid-simulation strategies and implicit numerical treatments
improve the efficiency of time advancement
\cite{li2025,hagelaar2000}.
Scharfetter--Gummel schemes and adaptive discretizations have
been investigated for plasma simulations
\cite{chen2026ccp1d,peng2020gs},
while randomized Krylov methods and reduced-order-model-enhanced
preconditioners can reduce linear-solver costs
\cite{zou2026sgmres,peng2025fgmres}.
Gas-kinetic schemes and wave-particle methods have also
been developed for simulations of partially ionized plasmas
\cite{pu2024gks,pu2025ugkwp}.
General synthetic iterative schemes have also been developed
to accelerate convergence in gas kinetic simulations and
neutral-particle transport in the plasma edge
\cite{su2020gsis,wen2026neutral}.
Parallel finite-volume plasma codes and the OpenFOAM-based
SOMAFOAM solver support spatially resolved plasma fluid simulations
\cite{chen2021,verma2021}.
Vidyut3D combines graphics processing unit (GPU) acceleration
with adaptive grids \cite{sitaraman2025}, while Hermes-3 provides
a framework for multi-component plasma simulations within BOUT++
\cite{dudson2024}.
GPU acceleration has also been applied to PIC/MCC simulations
\cite{juhasz2021}, and machine-learning-generated initial conditions
can reduce the time required to approach the target plasma state
\cite{powis2026}.
Machine-learning surrogate models also enable rapid plasma field
prediction across operating conditions and reactor geometries
\cite{zou2026ai4plasma1,yang2026ai4plasma2}.
These approaches reduce the computational cost of plasma simulations
at different levels.
However, in segregated fluid solvers using conventional spatial
domain decomposition, species equations remain sequential within
the same Message Passing Interface (MPI) communicator.
As spatial scaling approaches saturation, further mesh subdivision
provides diminishing performance gains.
Introducing concurrency between species equations while retaining
the existing spatial solver therefore offers a complementary route
to accelerating multi-species plasma fluid simulations.

Parallelization beyond physical space has been investigated in
kinetic and radiation-transport simulations.
For the unified gas-kinetic scheme (UGKS) \cite{ugks2010},
physical-space and velocity-space parallelization have been developed
for CPU and GPU implementations \cite{li2016,liu2020ugks,zhuang2026gpgpu}.
Memory-saving strategies have also been developed to improve the
parallel efficiency of UGKS \cite{zhang2025ugks}.
For the discrete unified gas-kinetic scheme \cite{dugks2013},
Zhang et al.\ proposed a unified X-space parallelization algorithm,
analyzing the relationship between communicator organization,
computational workload and communication \cite{zhang2022xspace}.
Similarly, discrete-ordinates transport methods combine spatial
decomposition with angular and energy-group parallelism
\cite{baker1998,andrs2026}.
The performance of parallel transport sweeps depends on task
granularity and execution dependencies, particularly for meshes
with cyclic dependencies \cite{vermaak2021}.
These studies demonstrate the potential of introducing additional
parallel dimensions and motivate the development of species-space
parallelism for multi-species plasma fluid simulations.

In plasma fluid simulations, species-space parallelization
must account for the numerical dependencies between different
physical equations. The Poisson equation couples charged-species
densities and surface charge, while the electron energy equation
requires electron density and positive-ion wall data.
Once the electric field and chemical sources are available,
many species transport equations can be solved independently.
Partitioned methods and concurrent coupling frameworks for
multiphysics systems have demonstrated that existing subsystem
solvers can be retained through appropriate treatments of
inter-subsystem coupling
\cite{huang2019partitioned,huang2020sdc,tang2015mui}.
Similar coupling and transport problems arise in combustion
and explosion modeling, atmospheric chemistry, subsurface
reactive transport, and aerosol dispersion
\cite{wang2024rp3,eastham2018gchp,hammond2007pflotran,liu2019ffd}.
For species-space parallelism, the challenge is to reorganize
these equations into concurrently executing groups without
altering the underlying discrete update. Furthermore, different
equations exhibit different computational costs and spatial
scaling characteristics. Effective species-space parallelization
must therefore balance equation workloads while accounting for
inter-group communication and numerical dependencies.

In this work, we propose a species-space MPI algorithm that combines
spatial domain decomposition with concurrent equation groups.
The numerical dependencies are preserved through the ordered
exchange of old, intermediate and updated states.
The numerical equivalence of the spatial-only and species-space
methods is established theoretically under identical numerical
conditions and exact equation solutions.
Computational workload, critical-path and communication models
are developed to analyze the resulting parallel performance.
An 11-species, 38-reaction Ar/O$_2$ plasma model is used to verify
numerical consistency, while passive neutral extensions isolate
the effect of transport workload.
Parallel performance is investigated with varying species counts,
mesh resolutions, MPI group allocations and preconditioners.
Particular attention is given to the acceleration mechanism,
computational resource cost and communication-related performance
limitations.

% END SECTION: 01_introduction.tex

\section{Numerical Model and Spatial-only MPI Baseline}
\label{sec:model}

This section introduces the numerical model shared
by the two parallel methods.
We first describe the governing equations, numerical
discretization and boundary conditions.
We then present the spatial-only MPI method, which
serves as the reference for the proposed species-space
MPI algorithm.

\subsection{Plasma fluid model and numerical method}

For an axisymmetric capacitively coupled plasma in cylindrical coordinates $(r,z)$, the density $n_s$ (m$^{-3}$) of transported species $s$ satisfies
\begin{equation}
 \partial_t n_s+\nabla\cdot\boldsymbol{\Gamma}_s=S_s,
 \label{eq:continuity}
\end{equation}
where $\boldsymbol{\Gamma}_s$ (m$^{-2}$\,s$^{-1}$) is particle flux and $S_s$ (m$^{-3}$\,s$^{-1}$) is net chemical production. Charged-species transport follows the drift--diffusion approximation,
\begin{equation}
 \boldsymbol{\Gamma}_s=Z_s\mu_s n_s\mathbf E-D_s\nabla n_s,
 \qquad \mathbf E=-\nabla\phi,
 \label{eq:flux}
\end{equation}
where $Z_s$ is the signed charge number, $\mu_s>0$ the mobility (m$^2$\,V$^{-1}$\,s$^{-1}$), $D_s$ the diffusivity (m$^2$\,s$^{-1}$), and $\phi$ the potential (V), with electric field $\mathbf E$ (V\,m$^{-1}$). All charged species are singly charged. Neutrals have $\boldsymbol{\Gamma}_s=-D_s\nabla n_s$; fixed background species participate in chemical reactions but have no transport equation. The potential and electron energy density satisfy
\begin{align}
 \nabla\cdot(\epsilon_0\nabla\phi)&=-\rho_c,
 &\rho_c&=e\sum_s Z_sn_s,
 \label{eq:poisson}\\
 \partial_t w_e+\nabla\cdot\mathbf Q_e
 &=-e\boldsymbol{\Gamma}_e\cdot\mathbf E+S_w,
 &w_e&=\tfrac32 n_ek_BT_e.
 \label{eq:energy}
\end{align}
Here $e>0$ is elementary charge, $\epsilon_0$ vacuum permittivity, $k_B$ the Boltzmann constant, and $\rho_c$ (C\,m$^{-3}$) signed charge density. Electron temperature $T_e$ is in K, energy density $w_e$ in J\,m$^{-3}$, energy flux $\mathbf Q_e$ in W\,m$^{-2}$, and source $S_w$ in W\,m$^{-3}$. For constant transport coefficients,
\begin{equation}
 \mathbf Q_e=\tfrac52 k_BT_e\boldsymbol{\Gamma}_e
             -\tfrac52 k_BD_en_e\nabla T_e.
 \label{eq:heat}
\end{equation}
The energy source includes reaction energy exchange and elastic electron--gas collisions. Electron-impact rates depend on mean electron energy $\bar\varepsilon=3k_BT_e/(2e)$ in eV. Gas temperature and transport coefficients are prescribed. For $N_R$ reactions,
\begin{equation}
 S_s=\sum_{a=1}^{N_R}(\nu''_{sa}-\nu'_{sa})\mathcal R_a,
 \qquad
 \mathcal R_a=k_a\prod_j n_j^{\nu'_{ja}},
 \label{eq:reaction}
\end{equation}
where $a$ indexes reactions, $j$ indexes species, and $\nu'_{sa}$ and $\nu''_{sa}$ are reactant and product stoichiometric coefficients. The reaction rate $\mathcal R_a$ (m$^{-3}$\,s$^{-1}$) is calculated using the rate coefficient $k_a$ (m$^3$\,s$^{-1}$ for binary reactions). The same rates determine chemical energy exchange and the exchange of particles with the fixed background gases.

Both MPI methods use the same finite-volume (FV) discretization, boundary conditions and solver settings on a structured cylindrical mesh. Only active plasma cells enter the transport equations. For a timestep $\Delta t=t^{n+1}-t^n$, $n_s^n$ denotes the old density, $n_s^*$ the intermediate solution directly from the linear solve, and $n_s^{n+1}$ the updated density after numerical treatment. With sources evaluated at the old state and held fixed, the cell-$K$ equation is
\begin{equation}
 \frac{V_K}{\Delta t}(n_{s,K}^*-n_{s,K}^n)
 +\sum_{f\in\partial K} A_f\Gamma_{s,Kf}^*
 =V_KS_{s,K}^{n},
 \label{eq:densityfv}
\end{equation}
where $V_K$ is cell volume, $\partial K$ its boundary faces, $A_f$ face area and $\Gamma_{s,Kf}^*$ outward normal flux. For an internal face from $K$ to $L$, centered diffusion and upwind drift give
\begin{equation}
 \Gamma_{s,f}^*=v_{s,f}n_{s,\mathrm{up}}^*
       -D_{s,f}\frac{n_{s,L}^*-n_{s,K}^*}{d_f},
 \quad v_{s,f}=-Z_s\mu_{s,f}\frac{\phi_L-\phi_K}{d_f}.
 \label{eq:faceflux}
\end{equation}
Here $d_f$ is the cell-center distance, $v_{s,f}$ normal drift velocity, and $\mu_{s,f},D_{s,f}$ face coefficients. The upwind density is $n_{s,K}^*$ for $v_{s,f}\geq0$ and $n_{s,L}^*$ otherwise. Assembly uses the current potential, old sources and prescribed transport and wall coefficients. Both methods apply the same conservative positivity treatment to electrons and selected ions, with a common cellwise source limiter preserving stoichiometric invariants when required (Appendix~\ref{app:numerical}).

To alleviate the explicit electron-drift timestep restriction, the semi-implicit Poisson interior discretization is
\begin{equation}
 \nabla\cdot[(\epsilon_0+e\Delta t\mu_en_e^n)\nabla\phi]
 =-\rho_c^n+e\Delta t\nabla\cdot(D_e\nabla n_e^n).
 \label{eq:phifix}
\end{equation}
This follows from $\rho_c\simeq\rho_c^n+e\Delta t\nabla\cdot\boldsymbol{\Gamma}_e$ and $\boldsymbol{\Gamma}_e\simeq\mu_en_e^n\nabla\phi-D_e\nabla n_e^n$, with ion charge held at its old value. Face coefficients use arithmetic averages; boundary electron fluxes and insulating-surface potentials enter through the boundary conditions. The resulting potential is used to solve charged-species transport in the current timestep.

The electron energy equation is solved for temperature using $n_e^*$, with temporal coefficient $3k_Bn_e^*/2$. The internal-face flux is
\begin{equation}
 Q_{e,f}=\tfrac52 k_B\Gamma_{e,f}^*T_{e,\mathrm{up}}^*
 -\tfrac52 k_BD_{e,f}\overline{n_e^*}_f
          \frac{T_{e,L}^*-T_{e,K}^*}{d_f},
 \label{eq:energyface}
\end{equation}
where $\overline{n_e^*}_f=(n_{e,K}^*+n_{e,L}^*)/2$ and the temperature upwind direction follows the electron particle flux. Old energy and frozen energy sources enter the right-hand side. Electric work uses the same particle flux and cell-to-face potential difference; thus both the energy matrix and electric work depend on $n_e^*$. Temperature is evaluated using the computed electron density.

The reactor contains metal electrodes, insulating annuli and grounded shielding. The powered electrode has $\phi_b=V_0\sin(2\pi f_{\mathrm{RF}}t)$, with voltage amplitude $V_0$ and radio-frequency (RF) excitation frequency $f_{\mathrm{RF}}$; other metal boundaries are grounded and $r=0$ has zero normal flux. Ion wall loss uses outward drift; positive ions generate secondary electrons. Electron wall flux combines thermal loss and secondary emission. Electron density uses old temperature and ion wall data, whereas electron energy requires intermediate positive-ion wall-adjacent densities $n_{i,+,w}^*$. Transported excited and atomic neutrals have zero wall density; backgrounds remain fixed.

For an insulating face $f$, effective capacitance per unit area $C_d$ (F\,m$^{-2}$) relates surface charge $\sigma_f$ (C\,m$^{-2}$) and boundary potential $\phi_{b,f}$:
\begin{equation}
 \sigma_f=C_d(\phi_{b,f}-\phi_{\rm ref})
            +\frac{\epsilon_0}{d_{Kf}}(\phi_{b,f}-\phi_K).
 \label{eq:capacitor}
\end{equation}
Here $d_{Kf}$ is the cell-center-to-face distance and $\phi_{\rm ref}$ the reference potential. Eliminating $\phi_{b,f}$ supplies the Poisson boundary coefficient and source. With outward normal directed out of the plasma, deposited current updates surface charge:
\begin{equation}
 \sigma_f^{n+1}=\sigma_f^n+\Delta t J_{n,f},
 \qquad
 J_{n,f}=e\sum_s Z_s\Gamma_{s,f}^{*,\mathrm{out}}.
 \label{eq:sigma}
\end{equation}
Here $J_{n,f}$ (A\,m$^{-2}$) is the deposited current density, evaluated from intermediate outward particle fluxes $\Gamma_{s,f}^{*,\mathrm{out}}$ with current wall coefficients, including secondary emission. Contributions are evaluated during density solves and summed once per face. The current field solve uses $\sigma_f^n$; the next uses $\sigma_f^{n+1}$ and updated cell fields.
These discrete equations define the numerical dependencies
that must be preserved when introducing concurrency
between equation solves.

\subsection{Spatial-only MPI and sequential species solution}
Spatial-only MPI partitions the structured axisymmetric mesh into contiguous axial slabs, retaining the radial mesh within each slab. Active-cell counts determine partition boundaries; each slab has at most two axial neighbors, simplifying halo exchange and matching partitions across equation groups. Each rank owns its local fields and matrix rows; the Portable, Extensible Toolkit for Scientific Computation (PETSc)~\cite{balay2024} solves distributed systems within the spatial communicator. Global fields are reconstructed for output.

All species equations are solved sequentially within this communicator (Fig.~\ref{fig:topology}(b)). Section~\ref{sec:algorithm} introduces concurrency between equations while preserving their numerical dependencies.

% BEGIN SECTION: 03_algorithm.tex

\section{Species-Space MPI Algorithm}
\label{sec:algorithm}

This section introduces the proposed species-space
MPI algorithm.
We first describe the parallel decomposition and
species assignment.
We then examine the numerical dependencies between
equations and establish the communication scheme.
Based on these dependencies, we construct the concurrent
timestep algorithm and establish its numerical equivalence
to the spatial-only method.
Finally, we develop computational workload, critical-path
and communication models to analyze parallel performance.

\subsection{Parallel decomposition and species assignment}

\begin{figure}[!htbp]
 \centering
 \includegraphics[width=.94\textwidth,height=.60\textheight,keepaspectratio]{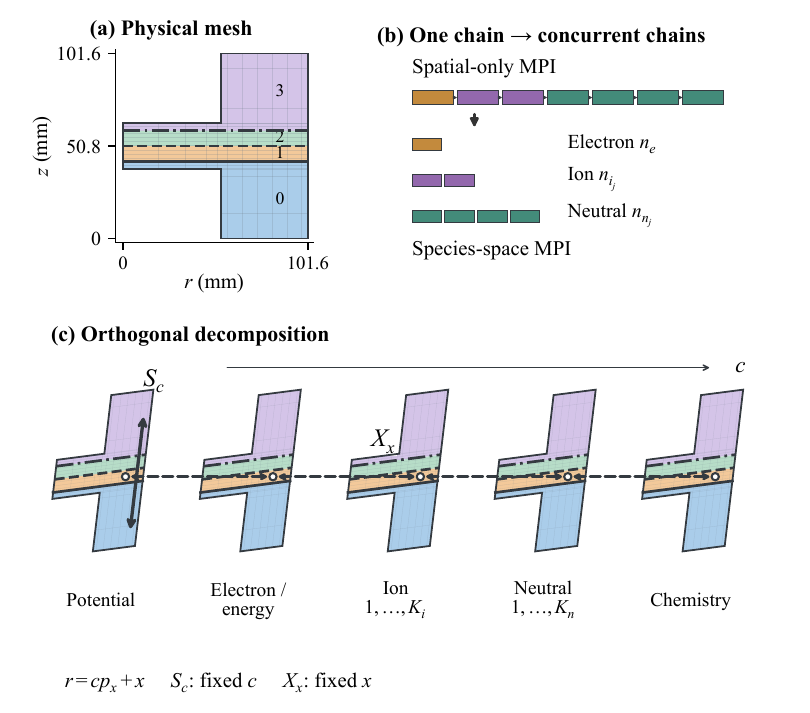}
 \caption{Spatial and species-space decomposition.
 (a) Gaseous Electronics Conference (GEC) reactor mesh
 with four illustrative axial subdomains.
 (b) Decomposition of a sequential equation chain into
 concurrent equation chains.
 (c) Spatial communicator $\mathcal S_c$ and cross-group
 communicator $\mathcal X_x$, represented by solid and
 dashed arrows, respectively.
 The index $c$ identifies the equation group; $r$ in panel (c) denotes $r_{\mathrm{MPI}}$, not the radial coordinate in panel (a).
 Ion and neutral species can each be assigned to multiple
 groups.
 Subdomain and equation colors distinguish spatial
 partitions and equation classes, respectively.}
 \label{fig:topology}
\end{figure}

Three groups are assigned to Poisson, electron density and energy, and chemistry, respectively. With $K_i$ ion groups and $K_n$ neutral groups, each containing $p_x$ spatial ranks, the total group count $R$ and rank count $P$ are
\begin{equation}
 R=3+K_i+K_n,\qquad P=Rp_x.
 \label{eq:layout}
\end{equation}
Let $r_{\mathrm{MPI}}$ denote the global MPI rank, $c$ the equation-group index and $x$ the spatial index within that group. Then $c=\lfloor r_{\mathrm{MPI}}/p_x\rfloor$, $x=r_{\mathrm{MPI}}\bmod p_x$, and $r_{\mathrm{MPI}}=cp_x+x$. The communicator families are
\begin{equation}
 \mathcal S_c=\{cp_x+x:0\leq x<p_x\},\qquad
 \mathcal X_x=\{cp_x+x:0\leq c<R\}.
 \label{eq:communicators}
\end{equation}
The spatial communicator $\mathcal S_c$ handles halo exchange and distributed solves; $\mathcal X_x$ connects identical axial subdomains across groups for direct exchange without mesh redistribution (Fig.~\ref{fig:topology}). Unlike velocity-space tasks~\cite{zhang2022xspace}, these groups perform distinct physical tasks with numerical dependencies.

Potential, electron/energy and chemistry have indices $0,1,R-1$. For zero-indexed ion and transported-neutral species lists $\mathsf I_j,\mathsf N_j$, the group $o(s)$ assigned to species $s$ is
\begin{equation}
 o(\mathsf I_j)=2+(j\bmod K_i),\qquad
 o(\mathsf N_j)=2+K_i+(j\bmod K_n).
 \label{eq:ownership}
\end{equation}
Fixed background species are retained in the chemistry group. Each group solves its equations in the prescribed order and retains required coupling fields. Cyclic assignment ensures that equation counts within each species class differ by at most one between groups. The effect of unequal equation costs is examined in Section~\ref{sec:efficiency}. Algorithm~\ref{alg:communicators} summarizes construction.

\begin{algorithm}[!htbp]
 \caption{Spatial and species-space decomposition}
 \label{alg:communicators}
 \small
 \begin{algorithmic}[1]
 \Require Physical mesh, species lists, $K_i,K_n,p_x$
 \Ensure Communicators $\mathcal S_c,\mathcal X_x$
 and species assignment
 \State Obtain $P,r_{\mathrm{MPI}}$ using
 \texttt{MPI\_Comm\_size} and \texttt{MPI\_Comm\_rank}
 \State Compute $R=3+K_i+K_n$; require $P=Rp_x$;
 set $c=\lfloor r_{\mathrm{MPI}}/p_x\rfloor$ and $x=r_{\mathrm{MPI}}\bmod p_x$
 \State Construct $\mathcal S_c$ using
 \texttt{MPI\_Comm\_split}(world,$c$,$x$)
 \State Construct $\mathcal X_x$ using
 \texttt{MPI\_Comm\_split}(world,$x$,$c$)
 \State Construct identical axial partitions based on
 active-cell counts and determine matrix-row offsets
 using \texttt{MPI\_Allgather} on $\mathcal S_c$
 \State Assign potential, electron/energy, and chemistry
 to groups $0,1,R-1$
 \State Assign ions and neutrals using
 Eq.~\eqref{eq:ownership}; retain fixed backgrounds
 in the chemistry group
 \State Verify matching spatial partitions and field
 layouts using \texttt{MPI\_Allreduce} on $\mathcal X_x$
 \State Establish distributed PETSc linear systems
 and solvers on $\mathcal S_c$
 \end{algorithmic}
\end{algorithm}

\subsection{Numerical dependencies and MPI communication}
\begin{figure}[!htbp]
 \centering
 \includegraphics[width=.94\textwidth,height=.60\textheight,keepaspectratio]{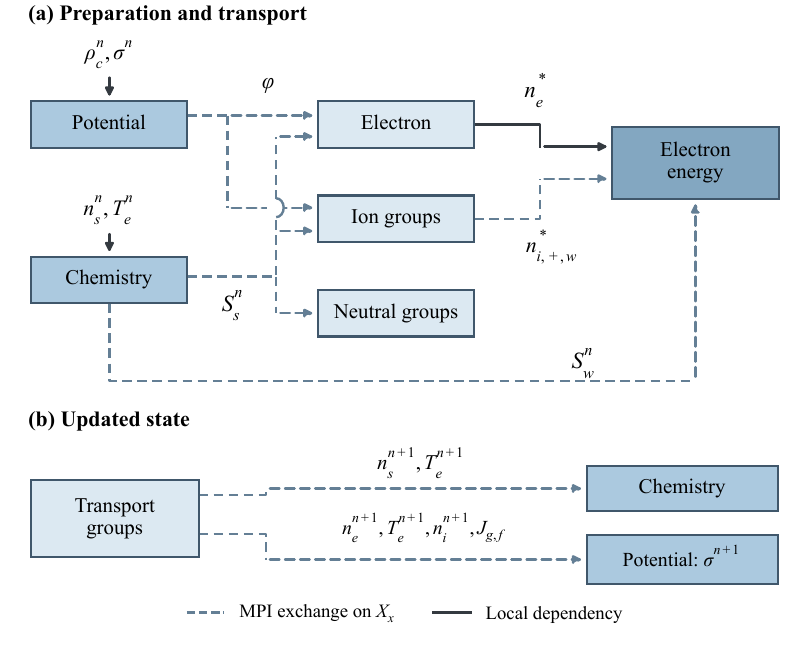}
 \caption{Numerical dependencies and data exchange within
 a timestep.
 Solid arrows indicate local numerical dependencies,
 and dashed arrows indicate inter-group MPI communication.
 Crossing lines do not indicate connected communication
 paths.
 Superscripts $n$, $*$, and $n+1$ denote the old state,
 intermediate solution, and updated state, respectively.
 Spatial halo exchange follows local numerical treatment
 and precedes the exchange of updated densities.
 Wall current contributions from each group determine the
 surface-charge update.}
 \label{fig:exchange}
\end{figure}

Figure~\ref{fig:exchange}(a) shows which inputs each equation requires. The Poisson equation and chemical sources depend on the old state, so neither calculation needs the other's result. Once the required potential, boundary data and frozen sources are available, the density equations in Eq.~\eqref{eq:densityfv} can be solved independently. In particular, electron density uses old positive-ion wall data. Electron energy is different: it requires the intermediate electron density $n_e^*$ and positive-ion wall-adjacent densities $n_{i,+,w}^*$ before numerical treatment.

Figure~\ref{fig:exchange}(b) shows the data needed for the next timestep. After numerical treatment and halo exchange, each updated ion density is sent to the potential group before delivery to chemistry. All transported densities are sent individually to chemistry in the prescribed species order. Updated positive-ion wall densities are sent to the electron/energy group; updated electron density and temperature are also sent together to the potential and chemistry groups. The potential group sums the wall current contributions once per insulating face to update surface charge.

Inter-group point-to-point transfers on $\mathcal X_x$ use separate header and payload messages with nonblocking \texttt{MPI\_Isend}/\texttt{MPI\_Irecv}; \texttt{MPI\_Waitall} completes requests before data use or buffer reuse. All boundary-data sends are initiated before waiting for completion. Within $\mathcal S_c$, halos use \texttt{MPI\_Sendrecv}, and PETSc assembly and Krylov subspace (KSP) operations use the same communicator. Ordered \texttt{MPI\_Bcast} on $\mathcal X_x$ distributes transport constants and boundary-face information (Appendix~\ref{app:communication}).

\subsection{Dependency-preserving concurrent timestep}
\begin{figure}[!htbp]
 \centering
 \includegraphics[width=.94\textwidth,height=.60\textheight,keepaspectratio]{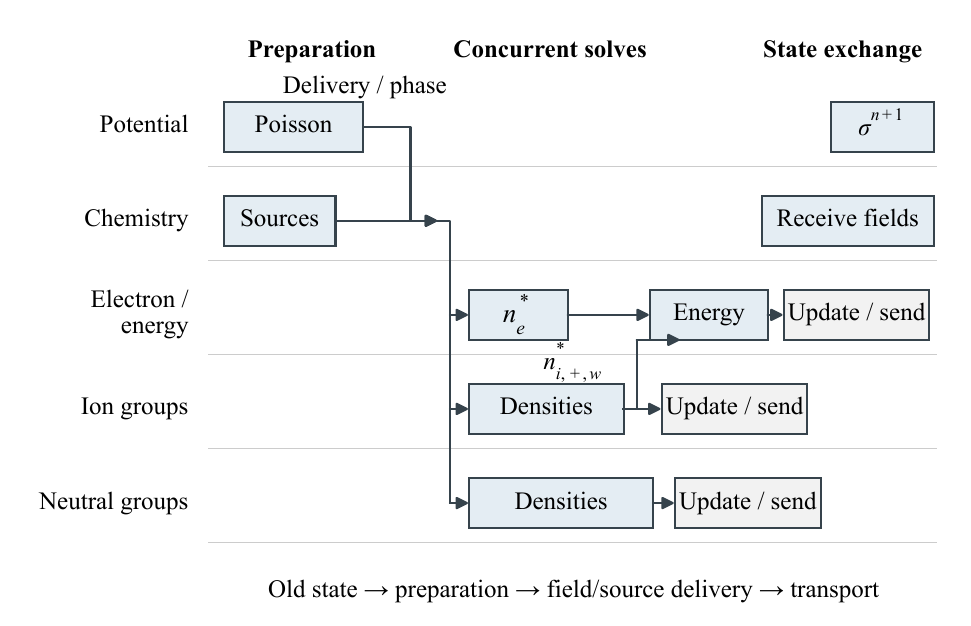}
 \caption{Dependency-preserving concurrent timestep.
 The Poisson solve overlaps with chemical-source evaluation
 from the old state.
 Field and boundary data exchange and phase sampling precede
 source distribution.
 The density equations are solved concurrently, while the
 electron energy equation requires the intermediate electron
 density and positive-ion wall densities.
 The widths of the computational stages indicate the
 execution sequence rather than measured durations.}
 \label{fig:path}
\end{figure}

Figure~\ref{fig:path} turns the dependencies in Fig.~\ref{fig:exchange} into an execution sequence. First, electron transport coefficients are prepared and exchanged, and the timestep is adjusted at the RF-cycle boundary if necessary. The Poisson solve and chemical-source evaluation then run concurrently. Next, potential and boundary data are distributed before RF-phase sampling with the new potential and old densities. Density sources are distributed in the prescribed order, followed by the energy source.

Each transport group starts its density solves as soon as its required inputs arrive. Ion groups send the required intermediate positive-ion wall densities to the electron/energy group, allowing the electron energy equation to be solved once all its inputs are available. Ion and neutral groups may apply numerical treatment during this energy solve. Finally, halo exchange and the updated-state transfers in Fig.~\ref{fig:exchange}(b) establish the next timestep. Each group waits for its required data through point-to-point and ordered collective operations. This preserves the timestep sequence without an additional all-rank barrier or overlapping successive timesteps (Algorithm~\ref{alg:step}).

\begin{algorithm}[!htbp]
 \caption{Dependency-preserving concurrent timestep
 on group $c$}
 \label{alg:step}
 \small
 \begin{algorithmic}[1]
 \Require Old state $U^n$ and species assignment from
 Algorithm~\ref{alg:communicators}
 \Ensure Updated state $U^{n+1}$, including
 surface charge $\sigma^{n+1}$
 \State Prepare and exchange electron transport coefficients;
 broadcast transport constants and determine $\Delta t$,
 adjusting to the RF-cycle boundary when necessary
 \If{$c=R-1$} \Comment{Chemistry group}
   \State Evaluate $S_s^n,S_w^n$ from the old state
\ElsIf{$c=0$} \Comment{Potential group}
   \State Solve Poisson on $\mathcal S_0$ using the old
   charge and $\sigma^n$; complete potential halo exchange
 \EndIf
 \State Exchange potential and boundary data, perform phase
 sampling, and distribute density sources in the prescribed
 order, followed by the energy source
 \For{each density equation assigned to group $c$,
 in the prescribed order}
   \State Assemble and solve on $\mathcal S_c$;
   retain $n_s^*$ and evaluate wall current contributions
 \EndFor
 \State Transfer intermediate positive-ion wall densities
 $n_{i,+,w}^*$ to the electron/energy group
\If{$c=1$} \Comment{Electron/energy group}
   \State Receive the required positive-ion wall densities and solve
   electron energy using $n_e^*$, $n_{i,+,w}^*$,
   old energy, and $S_w^n$
 \EndIf
 \State Apply the prescribed numerical treatment to obtain
 updated states
 \State Complete density halo exchange on $\mathcal S_c$
 using \texttt{MPI\_Sendrecv}
 \State Exchange updated densities individually in the
 prescribed species order: ions to potential, and all
 transported species to chemistry
 \State Transfer updated positive-ion wall densities to
 electron/energy, followed by $(n_e^{n+1},T_e^{n+1})$
 to potential and chemistry
 \State Evaluate diagnostics from the updated state in the chemistry
 group; transfer wall current contributions and update
 $\sigma^{n+1}$ in the potential group
 \State Complete remaining halo exchanges,
 RF statistics, and output; advance to the next timestep
 \end{algorithmic}
\end{algorithm}

\FloatBarrier
\Needspace{6\baselineskip}
\noindent\textbf{Numerical equivalence.}
Assume identical old states, meshes, timesteps, physical parameters and numerical treatments, and that each discrete equation has a unique solution and is solved exactly in exact arithmetic. The Poisson equation and chemical sources depend on the old state, giving identical potentials and sources. With the same boundary data and coefficients, each density equation in Eq.~\eqref{eq:densityfv} has the same global matrix and right-hand side:
\[
 A_s\boldsymbol n_{s,S}^*=\boldsymbol b_s=A_s\boldsymbol n_{s,H}^*,
\]
where $S$ and $H$ denote spatial-only and species-space MPI. Uniqueness gives identical intermediate densities and, consequently, identical inputs and solutions for the electron energy equation.

Identical numerical treatment and surface-charge updates (Eq.~\eqref{eq:sigma}) give the same discrete timestep map $\mathcal F_{\Delta t}$:
\[
 U_S^{n+1}=\mathcal F_{\Delta t}(U_S^n)
 =\mathcal F_{\Delta t}(U_H^n)=U_H^{n+1}.
\]
Starting from identical initial conditions, equivalence follows by induction. In practice, spatial partitioning, preconditioner blocks, iterative residuals and floating-point ordering may introduce differences, quantified in Section~\ref{sec:numerical-consistency}.

\subsection{Computation and communication model}
The decomposition and timestep sequence determine three aspects of performance: equation workload, the latest branch completion time and communication volume.

\medskip
\noindent\textbf{Computational workload.}
Consider $N_n$ transported neutral equations and
$N_c$ active cells.
Assume balanced spatial partitions and comparable
computational work per cell.

In spatial-only MPI, each rank solves all $N_n$
equations sequentially and handles approximately
$N_c/P_S$ cells per equation, where $P_S$ is the
spatial-only rank count.
In species-space MPI, cyclic assignment distributes
the equations among $K_n$ neutral groups.
Each group solves at most $\lceil N_n/K_n\rceil$
equations, and each rank handles approximately
$N_c/p_x$ cells per equation.

The per-rank neutral-transport workload in
spatial-only MPI and its maximum in species-space
MPI are therefore estimated as
\begin{equation}
 W_S\propto\frac{N_nN_c}{P_S},\qquad
 W_{H,\max}\propto
 \left\lceil\frac{N_n}{K_n}\right\rceil
 \frac{N_c}{p_x}.
 \label{eq:ownerwork}
\end{equation}
At fixed $p_x$, increasing $K_n$ reduces the maximum
number of sequential equations without changing
the spatial workload per equation.
This workload model does not directly predict
runtime, which also depends on matrix assembly,
solver iterations and intra-group communication.
Redistributing a fixed number of ion and neutral
groups, $K_i+K_n$, changes their equation chain
lengths without changing the total rank count
or spatial partition.

\medskip
\noindent\textbf{Critical path.}
Let $a_{i,g},a_{n,g},a_e$ be input-arrival times measured from timestep entry, with corresponding sequential service times $\tau_{i,g},\tau_{n,g},\tau_e$; $\tau_w$ denotes electron energy service. Let $\mathcal G_+$ denote the set of ion groups containing at least one positive-ion species and $d_{g\to w}$ be the interval from completion of group $g$'s density loop to completed intermediate wall-density delivery. With other electron-energy inputs available, the branch completion times are
\begin{equation}
\begin{aligned}
 f_{i,g}&=a_{i,g}+\tau_{i,g},\qquad f_{n,g}=a_{n,g}+\tau_{n,g},\\
 f_e&=a_e+\tau_e,\\
 f_w&=\max\left\{f_e,\max_{g\in\mathcal G_+}(f_{i,g}+d_{g\to w})\right\}+\tau_w,\\
 T_{\mathrm{branch}}&=\max\left\{f_w,\max_g f_{i,g},\max_g f_{n,g}\right\}.
\end{aligned}
\label{eq:criticalpath}
\end{equation}
Here $f_{i,g},f_{n,g},f_e$ are density-branch completion times, $f_w$ is energy completion, and $T_{\mathrm{branch}}$ is the completion time of the last density or electron-energy branch. Maxima cover the respective group sets. Solving Poisson and evaluating chemical sources concurrently can save at most the duration of the shorter calculation. Input-arrival times include the exchange of field and boundary data and the ordered distribution of sources. Numerical treatment, state exchange, surface-charge updates and other operations add to the timestep duration when they cannot overlap with equation solves. The group that finishes last may change between timesteps, so cumulative service times alone cannot determine the critical path.

\medskip
\noindent\textbf{Communication volume.}
Let $N_i$ count transported ions of both signs, $N_{i,+}$ positive ions, and $N_d=1+N_i+N_n$ transported density equations including electrons. The $G=1+K_i+K_n$ transport groups together with potential and chemistry give $R=G+2$. For spatial index $x$, $M_x$ counts local field entries including halos, $W_x$ wall-adjacent cells and $F_x$ insulating faces. Here $\phi_b$ denotes insulating-face potential, $J_{g,f}$ deposited current density from group $g$ and subscript $w$ wall-adjacent quantities. Table~\ref{tab:routes} lists transfers during a regular timestep for nonempty groups with surface charging enabled. Each packet comprises a 32-byte header and eight-byte double-precision values, sent as two messages.

\begin{table}[!htbp]
 \centering
 \small
 \caption{Point-to-point data transfers on $\mathcal X_x$
 per timestep.
 Payloads are expressed as the numbers of double-precision
 values, excluding packet headers.}
 \label{tab:routes}
 \begin{tabularx}{\textwidth}
 {@{}Ycc@{}}
 \toprule
 {\bfseries\boldmath Transfer: sending group $\to$ receiving group} & {\bfseries\boldmath Packets} & {\bfseries\boldmath Payload}\\\midrule

 $(\mu_e^n,D_e^n)$:
 electron $\to$ potential, chemistry
 & $2$ & $4M_x$\\

 $\phi$:
 potential $\to$ electron and ion groups
 & $1+K_i$ & $(1+K_i)M_x$\\

 $\phi_b$:
 potential $\to$ all other groups
 & $R-1$ & $(R-1)F_x$\\

 $S_s^n,S_w^n$:
 chemistry $\to$ corresponding equation groups
 & $N_d+1$ & $(N_d+1)M_x$\\

 $n_{i,+,w}^*$:
 ion groups $\to$ electron/energy
 & $N_{i,+}$ & $N_{i,+}W_x$\\

 $n_s^{n+1}$:
 transport groups $\to$ chemistry;
 ion groups $\to$ potential
 & $N_d+N_i$ & $(N_d+N_i)M_x$\\

 $n_{i,+,w}^{n+1}$:
 ion groups $\to$ electron
 & $N_{i,+}$ & $N_{i,+}W_x$\\

 $(n_e^{n+1},T_e^{n+1})$:
 electron $\to$ potential, chemistry
 & $2$ & $4M_x$\\

 $J_{g,f}$:
 transport groups $\to$ potential
 & $G$ & $GF_x$\\

 \bottomrule
 \end{tabularx}
\end{table}

Summing the transfers in Table~\ref{tab:routes} gives the
number of packets per spatial index, $q_{\rm pkt}$,
the total number of application-level send messages,
$N_{\rm msg}$, and the total header size in bytes,
$B_{\rm hdr}$:
\begin{equation}
 q_{\rm pkt}=7+K_i+2G+2N_d+N_i+2N_{i,+},\quad
 N_{\rm msg}=2p_xq_{\rm pkt},\quad
 B_{\rm hdr}=32p_xq_{\rm pkt}.
 \label{eq:packetcount-current}
\end{equation}

The total application payload per timestep in bytes is
\begin{equation}
 B_{\rm step}=8\sum_{x=0}^{p_x-1}\!
 \left[(10+K_i+2N_d+N_i)M_x
 +(2G+1)F_x+2N_{i,+}W_x\right].
 \label{eq:payload-current}
\end{equation}
The dominant source and density transfers scale with species count and field extent; at a fixed spatial partition, changing the group count redistributes the $N_d+N_i$ updated-density packets per spatial index without increasing their number. At fixed $K_i$, $p_x$ and species count, each additional neutral group adds $4p_x$ messages and $16\sum_x F_x$ payload bytes per timestep through boundary potential and wall-current exchange. Thus shorter equation chains need not substantially increase communication volume. The model counts inter-group point-to-point transfers during regular timesteps. Appendix~\ref{app:communication} defines the scope of the measured totals.

% END SECTION: 03_algorithm.tex

% BEGIN SECTION: 04_benchmark.tex

\FloatBarrier

\section{Benchmark Configuration and Numerical Verification}
\label{sec:verification}

This section introduces the benchmark configurations
and numerical settings.
We consider different species counts, mesh resolutions
and linear-solver settings.
We then verify the numerical consistency of the two
parallel methods under matched conditions.
Finally, we define the performance metrics and
statistical methods used in Section~5.

\subsection{Benchmark workloads and numerical settings}
The base Ar/O$_2$ model contains 11 species and 38 reactions: electrons, four ions, four transported reactive neutrals and two fixed backgrounds. The reaction mechanism is adapted from published Ar/O$_2$ chemistry and electron collision data~\cite{gao2024,lxcatPhelps}. Appendix~\ref{app:specification} specifies the reactions and rate coefficients. Adding 60, 120 or 256 passive neutrals produces 71-, 131- and 267-species workloads with diffusion, wall loss and numerical treatment but no contribution to chemical reaction sources, isolating transport workload from reactive chemistry.

\begin{table}[!htbp]
 \centering
 \small
 \caption{Benchmark configurations and numerical settings.
 Total mesh counts include inactive cells, while active-cell
 counts describe the transport domain.}
 \label{tab:benchmark}
 \begin{tabularx}{\textwidth}{@{}L{.29\textwidth}Y@{}}
 \toprule
 {\bfseries\boldmath Quantity} & {\bfseries\boldmath Setting}\\\midrule

 Gas composition and conditions
 & Ar/O$_2$ ratio of 80/20; 13.33 Pa; 300 K\\

 RF excitation
 & 13.56 MHz; voltage amplitude of 75 V\\

 Total species count
 & 11, 71, 131, 267\\

 Passive neutral species
 & 0, 60, 120, 256\\

 Transport equations
 & 4, 64, 124, or 260 neutral equations;
 four ion equations in all configurations\\

 Coarse mesh
 & $42\times130$: 5,460 total cells;
 4,812 active cells\\

 Fine mesh
 & $126\times390$: 49,140 total cells;
 43,308 active cells\\

 Large mesh
 & $178\times552$: 98,256 total cells;
 86,628 active cells\\

 Simulation interval
 & Cold initialization; five RF cycles;
 1,500 timesteps; 300 steps per RF cycle\\

 Timestep
 & $2.458210422812\times10^{-10}$ s;
 adjustment at RF-cycle boundaries\\

 Ion and neutral solver
 & GMRES\\

 Reference preconditioner
 & 64 local symmetric SOR sweeps per application;
 one global SOR iteration; $\omega=1$\\

 Preconditioner comparisons
 & SOR (24), SOR (36), and block Jacobi
 with local ILU\\

 \bottomrule
 \end{tabularx}
\end{table}

Three mesh resolutions retain the same physical extent, inputs and timestep. The 267-species workload on the Fine mesh is the main performance benchmark, providing a substantial transport workload for studying species-space parallelism. Both parallel methods use identical equation-specific solvers and tolerances. Ion and neutral transport uses generalized minimal residual (GMRES) iteration with successive over-relaxation (SOR): the reference applies 64 local symmetric sweeps per preconditioner application, one global SOR iteration and $\omega=1$. Comparisons use 24 or 36 sweeps and block Jacobi with local incomplete LU factorization (ILU), with other equation settings unchanged. The settings are denoted SOR (24), SOR (36), SOR (64) and ILU. SOR (64) provides a common reference for the systematic performance study; ILU tests whether the acceleration persists when individual equation costs and spatial scaling change. Table~\ref{tab:benchmark} and Appendix~\ref{app:specification} specify the parameters.

All performance benchmarks cover the same five-RF-cycle transient from prescribed initial conditions, with 300 timesteps per cycle and adjustment at RF boundaries.

\subsection{Numerical consistency}
\label{sec:numerical-consistency}
\begin{figure}[!htbp]
 \centering
 \includegraphics[width=.94\textwidth,height=.60\textheight,keepaspectratio]{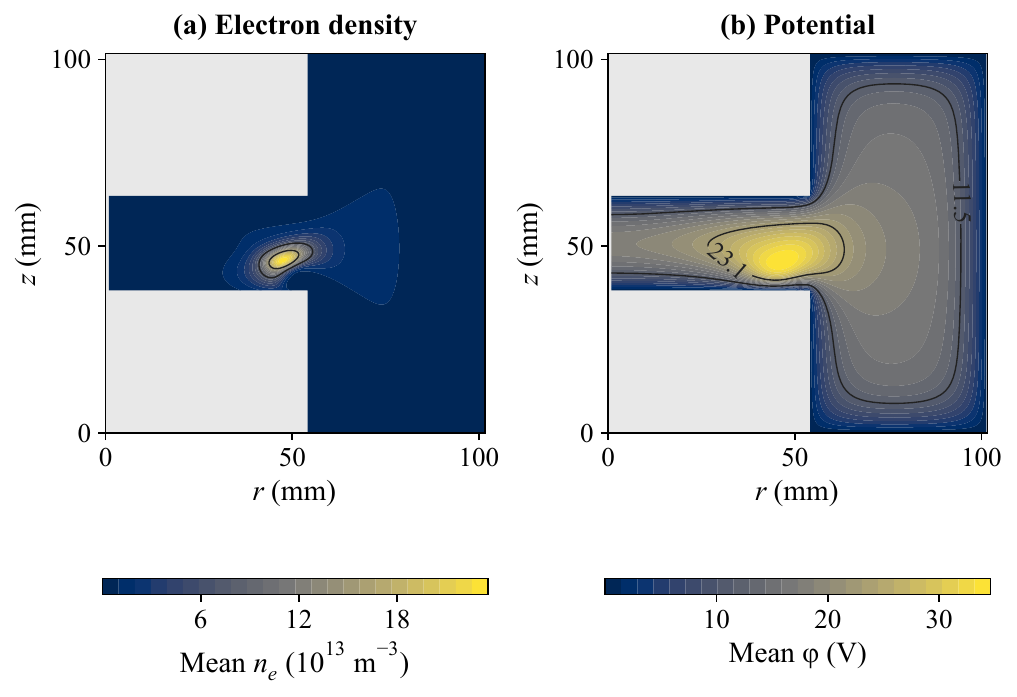}
 \caption{Period-averaged fields for the 11-species,
 38-reaction Ar/O$_2$ plasma model on the Fine mesh,
 obtained using 32-rank spatial-only MPI with the
 reference SOR preconditioner.
 (a) Electron density and (b) electric potential.
 The averaging interval is the fifth RF cycle,
 $4\leq t/T_{\rm RF}\leq5$, following cold initialization.
 Gray regions lie outside the active plasma domain.}
 \label{fig:physicalfields}
\end{figure}

To assess finite-precision consistency of the discrete update in Section~\ref{sec:algorithm}, the reactive Ar/O$_2$ model on the Fine mesh is computed using 32-rank spatial-only and 176-rank species-space MPI. Labels S$P$ and H$P$ denote the two methods with $P$ total ranks; group allocation is specified by $(K_i,K_n,p_x)$. Figure~\ref{fig:physicalfields} shows spatial-only electron density and potential averaged over $4\leq t/T_{\rm RF}\leq5$, with $T_{\rm RF}=1/f_{\rm RF}$:
\[
 \langle u\rangle
 =\frac{1}{T_{\rm RF}}\sum_k u_k\Delta t_k,
\]
The sum covers the timesteps in that RF period, with sampled field $u_k$ and increment $\Delta t_k$.

To quantify the differences between the two parallel
methods, the relative maximum norm and the volume-weighted
relative $L_2$ norm are employed:
\begin{align}
 E_\infty(u)
 &=
 \frac{\max_K|u_{H,K}-u_{S,K}|}
 {\max_K|u_{S,K}|},
 \label{eq:linf}\\
 E_2(u)
 &=
 \left[
 \frac{\sum_K V_K(u_{H,K}-u_{S,K})^2}
 {\sum_K V_Ku_{S,K}^2}
 \right]^{1/2}.
 \label{eq:l2}
\end{align}
Subscripts $S,H$ denote spatial-only and species-space fields; $K$ spans matched active cells of volume $V_K$. The first norm measures the maximum local difference relative to the reference amplitude, the second the volume-weighted global difference. Zero reference fields are handled separately; wall quantities and inventories are compared at matching faces or corresponding integral values.

\begin{table}[!htbp]
 \centering
 \small
 \caption{Relative maximum field differences $E_\infty$
 between S32 and H176 for the Ar/O$_2$ plasma model on
 the Fine mesh.
 Endpoint values correspond to $t=5T_{\rm RF}$, and
 period-averaged values cover $4\leq t/T_{\rm RF}\leq5$.
 An em dash indicates a quantity not reported in this
 comparison.}
 \label{tab:field_errors}
 \begin{tabular}{@{}lS[table-format=1.2e-1]S[table-format=1.2e-1]@{}}
 \toprule
 {\bfseries\boldmath Field} & \numhead{\bfseries\boldmath Endpoint} & \numhead{\bfseries\boldmath Period average}\\\midrule

 Electron density
 & 3.80e-9
 & 3.82e-9\\

 Potential
 & 5.94e-9
 & 9.19e-9\\

 Electron temperature
 & 8.78e-9
 & \numdash\\

 \bottomrule
 \end{tabular}
\end{table}
Table~\ref{tab:field_errors} gives endpoint and period-average differences of order $10^{-9}$ (spatial distributions in Fig.~\ref{fig:equivalencecontours}). The \AcceptedCount{} main performance observations and 14 additional ILU observations satisfy the consistency criterion $E_\infty,E_2\leq10^{-4}$ for the corresponding temperatures, densities, inventories and surface charges, with maxima $1.44\times10^{-5}$ and $1.30\times10^{-5}$. Supplementary conservation and consistency tests, including concurrent preparation across an RF boundary, are reported in Appendix~\ref{app:numerical}; independent profiles also meet the consistency criterion (Appendix~\ref{app:communication}).

\FloatBarrier

\subsection{Performance measurement and statistical comparisons}
\label{sec:measurement}

Wall-clock time and rank-seconds quantify parallel performance; equation service and communication measurements explain the acceleration mechanism.

\medskip

\noindent\textbf{Computational platform and timing.}
Measurements use exclusive 32-core Hygon 7285 nodes, one MPI rank per physical core and single-threaded numerical libraries. The code is compiled in release mode using GCC 12.2, with Open MPI 5.0.6 and PETSc 3.22.2. Comparisons use the same executable, numerical settings and core-binding policy.

Wall-clock time $T$ is the maximum elapsed time across MPI ranks, measured from after \texttt{PetscInitialize}, before configuration loading, until the final collective check of the exit status. It includes initialization, initial field solve, time advancement, statistics, output and local solver cleanup, but excludes final PETSc and communicator cleanup, queueing and external verification. No timing barrier is added within the timestepping loop.

\medskip
\noindent\textbf{Performance metrics.}
For $P$ MPI ranks, computational resource cost in rank-seconds is
\[
 C=PT.
\]
For paired comparison $j$, with spatial-only and species-space rank counts $P_S,P_H$ and respective times $T_{S,j},T_{H,j}$,
\begin{equation}
 s_j=\frac{T_{S,j}}{T_{H,j}},\qquad
 C_{\mathrm{rel},j}=\frac{P_HT_{H,j}}{P_ST_{S,j}}.
 \label{eq:paired}
\end{equation}
The cost ratio is the rank-count ratio divided by speedup; for additional ranks, both time and cost decrease when speedup exceeds the rank-count ratio.

\medskip
\noindent\textbf{Repeated measurements and statistical comparisons.}
Performance measurements comprise paired and unpaired runs. Paired runs compare different configurations within the same resource allocation, whereas unpaired runs are measurements outside these paired comparisons. Within each paired comparison, configurations are run sequentially, with the order reversed in selected allocations.
The main scaling and group-redistribution results use the medians of three paired ratios,
\[
 s_{\rm pair}=\operatorname{median}_j(s_j),\qquad
 C_{\mathrm{rel,pair}}=\operatorname{median}_j(C_{\mathrm{rel},j}).
\]
The main scaling comparisons use the fastest tested spatial-only configuration for each preconditioner. Parameter studies without a complete paired design use ratios of configuration medians:
\[
 s_{\rm med}=\frac{\widetilde T_S}{\widetilde T_H},\qquad
 C_{\mathrm{rel,med}}=\frac{P_H\widetilde T_H}{P_S\widetilde T_S},
\]
where $\widetilde T_S$ and $\widetilde T_H$ are the median wall-clock times of all valid performance runs for the respective configurations, unless otherwise specified. Sample counts are reported for each comparison, with observed minima and maxima where repeated measurements are available. Separate profiling runs measure individual computational stages to explain the overall acceleration.

\medskip
\noindent\textbf{Equation service time and communication analysis.}
Equation service time is the elapsed time measured on each MPI rank after the required inter-group data arrive. It includes equation assembly, linear solution, solution processing, solver setup and intra-group communication, but excludes waiting for inter-group inputs and subsequent global state updates.

For neutral transport, five mutually exclusive components make up the equation service time. FV assembly includes the construction of the finite-volume matrix, right-hand side, boundary contributions and initial guess. PETSc assembly includes filling and assembling the distributed matrix and vectors. Linear solve (KSP) includes iterative solution and preconditioner application within \texttt{KSPSolve}. Solution processing includes equation-local checks, solution extraction, scaling, field reconstruction and spatial halo exchange. Solver setup and other operations include linear-system preparation, explicit solver and preconditioner setup, and remaining equation-call overhead. Each component includes any associated intra-group communication and waiting.

The neutral-equation breakdown uses all five timing components from the rank with the largest cumulative neutral equation service time in each configuration. Profiling runs are excluded from the main performance statistics. Appendix~\ref{app:communication} gives the profiling settings, comparison with control runs and clock uncertainties. The timelines use the same logical start and end points within a timestep. Time spent completing communication includes waiting for data, MPI progress and transfer.

% END SECTION: 04_benchmark.tex

% BEGIN SECTION: 05_results.tex

\section{Parallel Performance and Discussion}
\label{sec:performance}

This section investigates the parallel performance of
the proposed algorithm.
We first examine its scaling characteristics and explain
the acceleration mechanism.
We then study the effects of species count and mesh
resolution on parallel performance.
Based on these results, we investigate group allocation
and linear-solver settings to improve computational
efficiency.
Finally, we analyze the critical path and communication
waiting to identify the remaining performance bottlenecks.

\subsection{Parallel Scaling and Acceleration Mechanism}
\label{sec:scalability}

\begin{figure}[!htbp]
 \centering
 \includegraphics[width=.94\textwidth,height=.60\textheight,keepaspectratio]{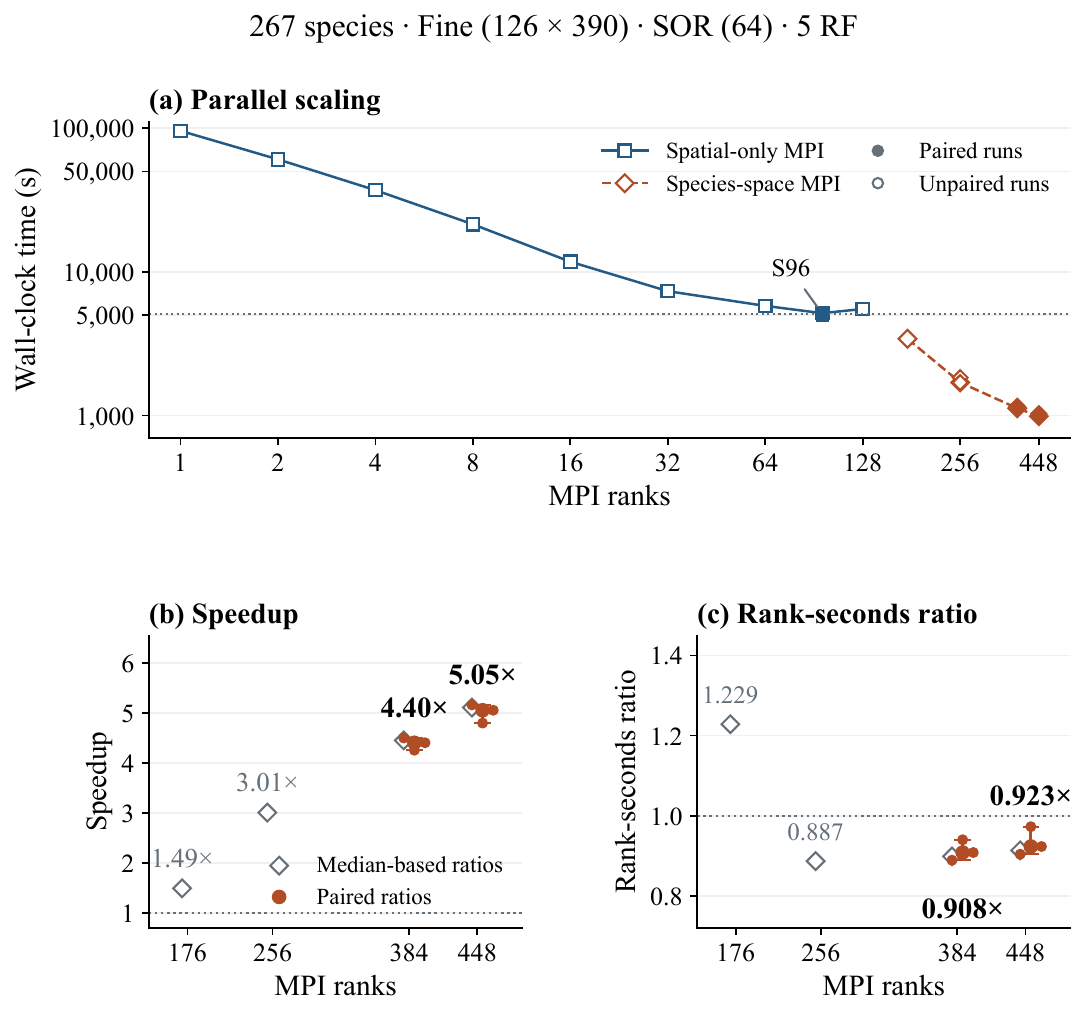}
 \caption{Parallel scaling of the 267-species transport
 workload on the Fine mesh with SOR (64), over five RF
 cycles (1500 timesteps).
 (a) Wall-clock time: squares and diamonds represent
 spatial-only and species-space MPI, respectively.
 Open and filled markers denote unpaired and paired
 runs, respectively.
 (b,c) Speedup and rank-seconds ratio: open diamonds
 represent ratios of configuration medians, while filled
 circles represent individual paired ratios, with their
 medians and observed ranges indicated.
 Ratios use the 96-rank spatial-only configuration
 (S96) as the baseline: $T_{S96}/T_H$ for speedup and
 $P_HT_H/(96T_{S96})$ for the rank-seconds ratio.
 Dotted lines mark the S96 median time in (a) and unity in (b,c).
 Horizontal offsets distinguish measurements at coincident
 rank counts.
 Species-space configurations use $K_i=4$, $p_x=16$,
 and $K_n=4,9,17,21$.}
 \label{fig:v3scaling}
\end{figure}

\noindent\textbf{Spatial scaling and species-space parallel performance.}
Figure~\ref{fig:v3scaling} compares the 267-species workload on the Fine mesh. Spatial-only MPI reaches its shortest tested median time of 5109.62~s at 96 ranks; the 128-rank measurement increases to 5521.32~s. Species-space MPI instead retains $p_x=16$ and distributes the 260 neutral equations among concurrent groups, extending performance beyond the observed spatial scaling limit.

Relative to S96, H448 achieves a median paired speedup of \PairedSpeedup{} (range 4.80--5.16) and rank-seconds ratio of \PairedCostRatio{}, saving 7.7\% in resource cost. H384 achieves corresponding ratios of 4.40 and 0.908, a lower-cost but slower alternative. Table~\ref{tab:resources} reports all paired observations and configuration summaries.

\begin{table}[!htbp]
 \centering
 \small
 \caption{Wall-clock time and resource cost for the
 267-species transport workload on the Fine mesh with
 SOR (64).
 Upper block: summaries of all valid performance
 measurements for each configuration.
 $T$ is the median wall-clock time for each configuration,
 $PT$ is the corresponding resource cost, and $n$ is
 the number of distinct allocations.
 S96, H384, and H448 each include one unpaired measurement
 and three paired measurements.
 Lower block: individual measurements from the three
 paired comparisons, with speedups and resource-cost
 ratios defined in Eq.~\eqref{eq:paired}.
 Here $s_{384}$ and $s_{448}$ are speedups relative to S96,
 and $C_{\mathrm{rel},448}$ is the H448 rank-seconds ratio.
 The last row gives medians of the three paired ratios;
 its time entries are left blank.
 Bold wall-clock times identify the fastest tested
 configuration within each MPI method.}
 \label{tab:resources}

 \textbf{(a) Scaling results}\par\smallskip
 % BEGIN GENERATED BLOCK: table_resources
 \begin{tabular*}{\linewidth}
 {@{\extracolsep{\fill}}lS[table-format=3.0]S[table-format=5.2]S[table-format=3.2]S[table-format=1.0]@{}}
 \toprule
 {\bfseries\boldmath Layout} & \numhead{\bfseries\boldmath Ranks} & \numhead{\bfseries\boldmath $T$ (s)} & \numhead{\bfseries\boldmath $PT$ ($10^3$ s)} & \numhead{\bfseries\boldmath $n$}\\\midrule
 S1   & 1   & 95819.36 & 95.82  & 1\\
 S2   & 2   & 60680.61 & 121.36 & 1\\
 S4   & 4   & 37038.66 & 148.15 & 1\\
 S8   & 8   & 21441.45 & 171.53 & 1\\
 S16  & 16  & 11767.34 & 188.28 & 1\\
 S32  & 32  & 7342.33  & 234.95 & 1\\
 S64  & 64  & 5799.78  & 371.19 & 1\\
 \textbf{S96} & 96 & \bfseries 5109.62  & 490.52 & 4\\
 S128 & 128 & 5521.32  & 706.73 & 1\\
 H176 & 176 & 3424.02  & 602.63 & 1\\
 H256 & 256 & 1699.00  & 434.94 & 4\\
 H384 & 384 & 1147.79  & 440.75 & 4\\
 \textbf{H448} & 448 & \bfseries 1000.26  & 448.12 & 4\\
 \bottomrule
 \end{tabular*}
 % END GENERATED BLOCK: table_resources

 \par\medskip

 \textbf{(b) Paired comparisons}\par\smallskip
 % BEGIN GENERATED BLOCK: table_core_pairs
 \begin{tabular*}{\linewidth}
 {@{\extracolsep{\fill}}lS[table-format=4.2]S[table-format=4.2]S[table-format=4.2]
 S[table-format=1.3]S[table-format=1.3]S[table-format=1.3]@{}}
 \toprule
 {\bfseries\boldmath Pair} & \numhead{\bfseries\boldmath S96 (s)} & \numhead{\bfseries\boldmath H384 (s)} & \numhead{\bfseries\boldmath H448 (s)} & \numhead{\bfseries\boldmath $s_{384}$} & \numhead{\bfseries\boldmath $s_{448}$} & \numhead{\bfseries\boldmath $C_{\mathrm{rel},448}$}\\\midrule
 1 & 5139.08 & 1142.15 & 995.48
 & 4.499 & 5.162 & 0.904\\
 2 & 4949.52 & 1163.20 & 1031.65
 & 4.255 & 4.798 & 0.973\\
 3 & 5080.16 & 1153.42 & 1005.05
 & 4.404 & 5.055 & 0.923\\
  \midrule
 \textbf{Median} & \numdash & \numdash & \numdash
 & \bfseries 4.40 & \bfseries 5.05 & \bfseries 0.923\\
 \bottomrule
 \end{tabular*}
 % END GENERATED BLOCK: table_core_pairs

\end{table}
The fastest tested spatial-only configuration is the main reference for minimizing time-to-solution; S1 instead has the lowest observed rank-seconds cost but takes 95,819.36~s. Thus the preferred allocation depends on the optimization objective.

\medskip
\noindent\textbf{Per-equation computational cost.}
To explain spatial scaling, define the mean per-equation service time for equation class $q$ in group $c$ using the timer in Section~\ref{sec:measurement}:
\begin{equation}
 \overline T_{q,c}
 =
 \frac{
 \max_{r_{\mathrm{MPI}}\in\mathcal S_c}
 \sum_{k=1}^{N_{q,c}}\tau_{q,c,r_{\mathrm{MPI}},k}
 }{N_{q,c}},
 \label{eq:equationservice}
\end{equation}
Here $N_{q,c}$ is the solve count and $\tau_{q,c,r_{\mathrm{MPI}},k}$ the service time on rank $r_{\mathrm{MPI}}$ for solve $k$. The largest cumulative rank time is divided by the solve count. Over five RF cycles, Poisson is solved 1501 times, electron density and energy each 1500 times, ions 6000 times and neutrals 390,000 times. Species-space class means weight group means by solve counts.

\begin{figure}[!htbp]
 \centering
 \includegraphics[width=.94\textwidth,height=.60\textheight,keepaspectratio]{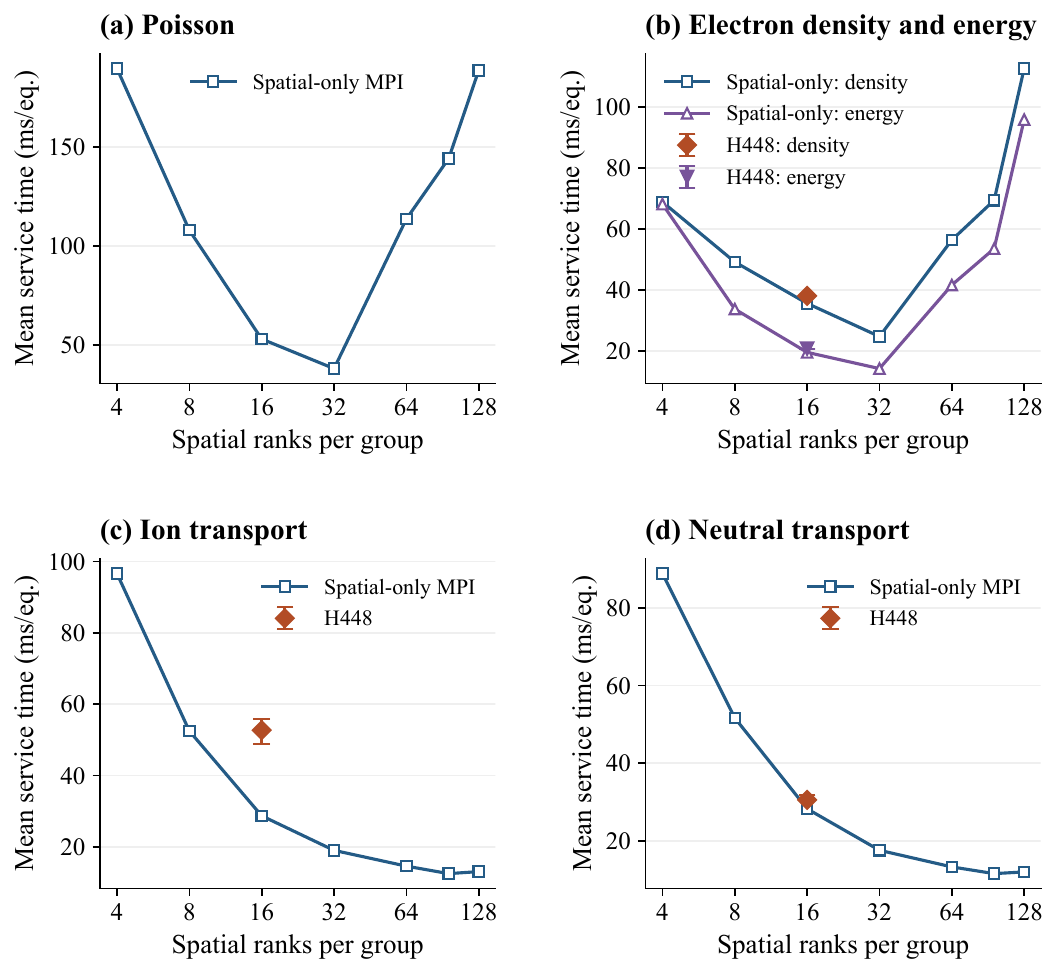}
 \caption{Mean per-equation service time for the
 267-species transport workload on the Fine mesh with
 SOR (64), over five RF cycles.
 (a) Poisson equation,
 (b) electron density and energy equations,
 (c) ion transport equations, and
 (d) neutral transport equations.
 Open markers denote spatial-only MPI with 4--128 ranks,
 and filled markers denote 448-rank species-space MPI
 (H448) with $p_x=16$.
 Whiskers indicate the range of transport-group means.
 The species-space Poisson timer additionally includes
 field delivery and is therefore omitted from the
 comparison.}
 \label{fig:equationcost}
\end{figure}
Figure~\ref{fig:equationcost} reveals different spatial scaling characteristics. From 32 to 96 spatial ranks, mean neutral and ion service times decrease from 17.56 and 19.03~ms to 11.56 and 12.51~ms, whereas Poisson, electron density and energy increase from 37.96, 24.70 and 14.18~ms to 144.28, 69.40 and 53.54~ms. A common spatial communicator must balance these different behaviors. The large neutral workload initially outweighs the increasing costs of the other equations, but neutral service also increases at 128 ranks.

H448 has a mean neutral service time of 30.55~ms, compared with 28.24~ms for spatial-only MPI at the same spatial granularity (16 ranks); ion service also increases. The neutral transport acceleration therefore comes from shorter sequential equation chains rather than faster individual neutral solves.

\begin{figure}[!htbp]
 \centering
 \includegraphics[width=.94\textwidth,height=.60\textheight,keepaspectratio]{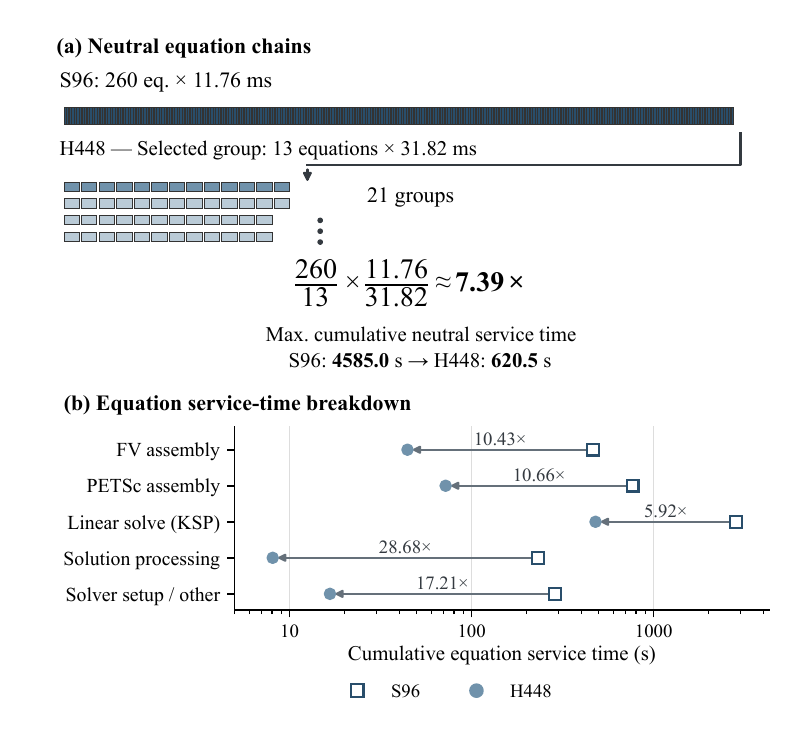}
 \caption{Independent neutral equation service profiles
 for 96-rank spatial-only MPI (S96) and 448-rank
 species-space MPI (H448), using the 267-species transport
 workload on the Fine mesh with SOR (64), over five RF
 cycles.
 (a) Sequential equation chain lengths and per-equation
 service times.
 Species-space MPI distributes the 260 neutral equations
 among 21 groups, each containing 12--13 equations;
 the selected group contains 13.
 The two cumulative totals are rankwise maxima
 over five RF cycles
 [Eq.~\eqref{eq:neutralservice}], rather than sums
 over ranks or full-simulation wall-clock times.
 (b) Exclusive equation-service components and their
 reduction factors for the ranks with the largest
 cumulative neutral service times, namely ranks 58
 and 211 in S96 and H448, respectively.
 The five components sum to the cumulative neutral
 equation service time of each selected rank.
 Solution processing includes spatial halo exchange.
 Component definitions are given in
 Section~\ref{sec:measurement}.
 Logarithmic lengths represent relative changes.
 The neutral service-time ratio of 7.39 and the main
 paired wall-clock speedup of 5.05 describe different
 performance quantities.}
 \label{fig:bestbreakdown}
\end{figure}

\medskip
\noindent\textbf{Acceleration through shorter equation chains.}
Independent profiles of S96 and H448 quantify this mechanism. Unlike the class-averaged times in Fig.~\ref{fig:equationcost}, this analysis selects the rank with the largest cumulative neutral service time in each run. Define this time as
\begin{equation}
 T_{N,\max}
 =
 \max_{r_{\mathrm{MPI}}\in\mathcal R_N}
 \sum_{k=1}^{1500}t_{N,r_{\mathrm{MPI}},k},
 \label{eq:neutralservice}
\end{equation}
where $\mathcal R_N$ contains neutral-equation ranks and $t_{N,r_{\mathrm{MPI}},k}$ is the service time of rank $r_{\mathrm{MPI}}$ for its assigned neutral equations at timestep $k$. Figure~\ref{fig:bestbreakdown} breaks down the time on the selected ranks.

The 260 sequential neutral equations of S96 are distributed over 21 groups in H448, each solving 12--13 equations. The selected H448 rank belongs to a 13-equation group, reducing the chain length twentyfold, while its mean per-equation service increases from 11.76 to 31.82~ms (2.71-fold). Their combined effect is
\begin{equation}
 \frac{T_{N,\max,S}}{T_{N,\max,H}}
 =
 \frac{260\times1500}{13\times1500}
 \frac{\overline T_{N,S}}{\overline T_{N,H}}
 \simeq
 \frac{260}{13}\frac{11.76}{31.82}
 \simeq7.39.
 \label{eq:chaincompression}
\end{equation}
where $\overline T_{N,S}$ and $\overline T_{N,H}$ refer to the selected ranks. The maximum cumulative neutral service time decreases from 4585.02 to 620.50~s. The chain-length reduction dominates the higher per-equation cost, consistent with Eq.~\eqref{eq:ownerwork}; the cell-based workload estimate does not directly predict runtime because assembly, iterative solution and intra-group communication also affect service time.

Figure~\ref{fig:bestbreakdown}(b) identifies linear solution as the dominant component of neutral equation service time. KSP time accounts for 61.8\% and 77.2\% of the cumulative service time on the selected ranks in S96 and H448, respectively. The cumulative KSP time decreases by approximately 2356~s. FV and PETSc assembly together contribute a further reduction of approximately 1114~s. These three components account for 87.5\% of the total reduction in cumulative neutral equation service time. Solution processing, solver setup and other operations also require less cumulative time. Shortening the sequential equation chains therefore reduces the repeated costs of the entire neutral transport solution process, rather than only the linear solve.

The 7.39-fold reduction describes the maximum cumulative neutral equation service time, whereas the paired speedup of \PairedSpeedup{} describes overall simulation performance. Other coupled plasma equations, data exchange, initialization and output also contribute to the overall runtime. Section~\ref{sec:mechanisms} further examines how numerical dependencies between plasma equations and the exchange of physical quantities limit further acceleration.

\begin{figure}[!htbp]
 \centering
 \includegraphics[width=.94\textwidth,height=.60\textheight,keepaspectratio]{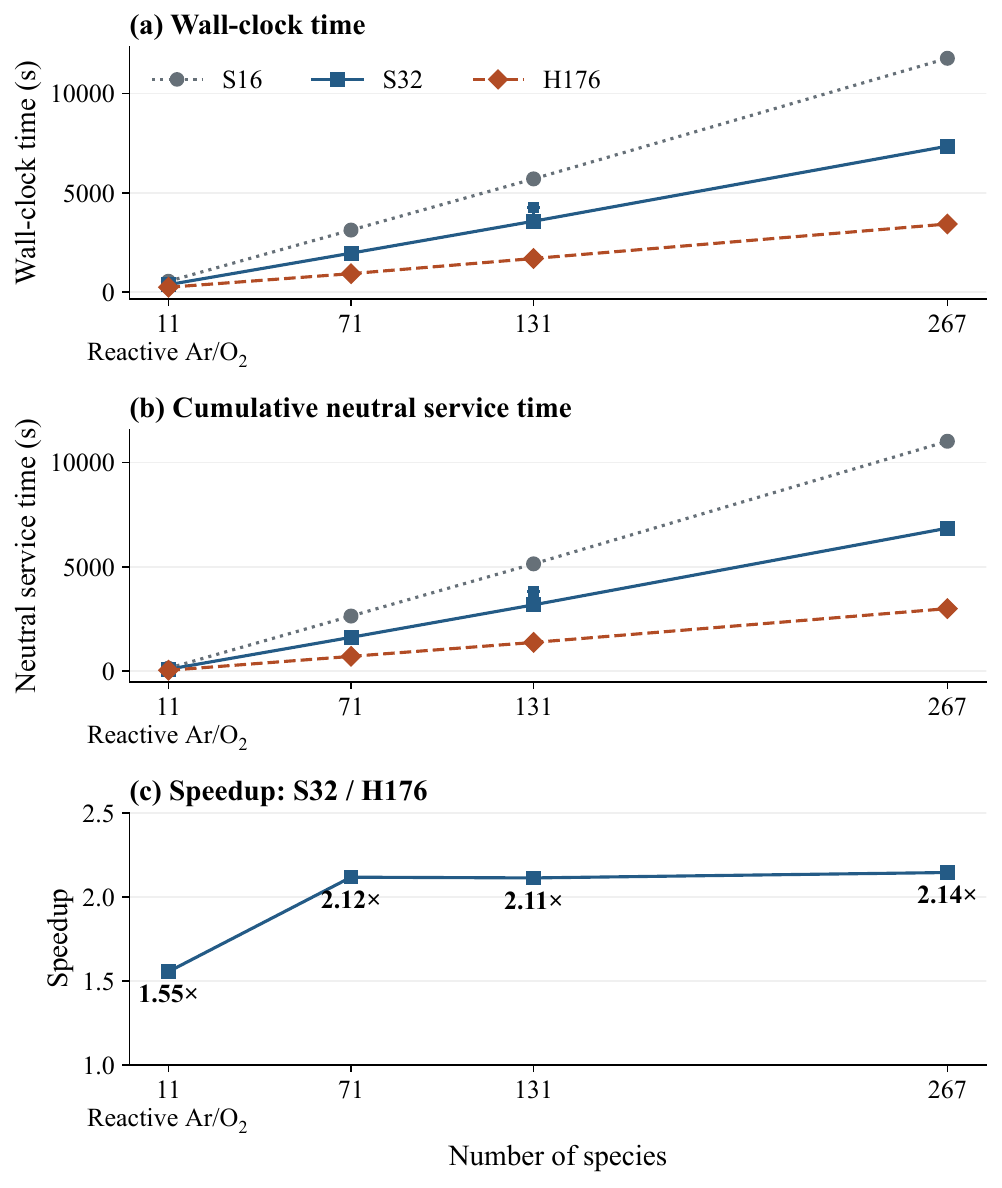}
 \caption{Effect of species count on parallel performance
 on the Fine mesh with SOR (64), over five RF cycles.
 S16 and S32 denote 16- and 32-rank spatial-only MPI,
 while H176 denotes 176-rank species-space MPI with
 $(K_i,K_n,p_x)=(4,4,16)$.
 The first point represents the reactive Ar/O$_2$ model,
 and the remaining workloads include additional passive
 neutral species.
 (a) Wall-clock time.
 (b) Maximum cumulative neutral equation service time
 over ranks, as defined in Eq.~\eqref{eq:neutralservice}.
 (c) Speedup of H176 relative to S32, calculated as
 $\widetilde T_{S32}/\widetilde T_{H176}$.
 S32 and H176 each have three observations for the
 11- and 131-species workloads; the remaining configurations
 have one observation each.
 Markers in (a,b) represent configuration medians,
 and error bars indicate the observed minimum and
 maximum values for repeated measurements.}
 \label{fig:v3species}
\end{figure}

\medskip
\noindent\textbf{Effect of species count.}
Since chain length is central to the acceleration mechanism, Fig.~\ref{fig:v3species} isolates the effect of species count using fixed S16, S32 and H176 configurations, the latter with $(K_i,K_n,p_x)=(4,4,16)$. The 11-, 71-, 131- and 267-species workloads contain 4, 64, 124 and 260 neutral equations, giving maximum group assignments of 1, 16, 31 and 65.

Cumulative neutral service time increases from 90.54 to 6849.87~s for S32 and from 41.13 to 2996.55~s for H176. S32 is faster than S16 for all four workloads. Relative to S32, H176 achieves speedups of 1.55, 2.12, 2.11 and 2.14, respectively. The largest increase in speedup occurs when passive neutrals are first added; at fixed group count, both workloads grow with species count (Eq.~\eqref{eq:ownerwork}), so speedup does not grow proportionally.

Based on configuration medians, the 11-species reactive case achieves 1.55-fold speedup with 5.5 times as many ranks, at a rank-seconds ratio of 3.539. With few transport equations, the reactive model offers less concurrency; at higher species counts, further gains may require more equation groups.

\Needspace{7\baselineskip}
\noindent\textbf{Effect of mesh resolution.}
Species count determines the number of transport
equations, whereas mesh resolution determines the
spatial workload of each equation.
As discussed earlier, species-space parallelism
provides additional concurrency when spatial scaling
approaches saturation.
We therefore examine how mesh resolution affects
the spatial scaling limit and the benefit of
species-space parallelism.
Table~5 compares three mesh resolutions for the
267-species workload at a fixed H256 configuration.

\begin{table}[!htbp]
 \centering
 \small
 \caption{Effect of mesh resolution on parallel performance
 for the 267-species transport workload with SOR (64),
 over five RF cycles.
 The Coarse, Fine, and Large meshes contain 5460,
 49,140, and 98,256 total cells, respectively.
 Wall-clock times are configuration medians in seconds.
 H256 uses $(K_i,K_n,p_x)=(4,9,16)$.
 Bold wall-clock values identify the fastest tested
 spatial-only configurations; their time and resource-cost
 ratios are also highlighted.
 Fine-mesh S96 and H256 each have four observations,
 with ranges of 4949.52--5158.52 and
 1692.05--1839.88~s, respectively.
 Large-mesh S96 and S128 each have two observations,
 with ranges of 9423.41--9473.15 and
 9383.38--9476.56~s, respectively.
 Other entries have one observation; em dashes indicate
 untested configurations.
 Time and resource-cost ratios use configuration medians,
 with $C_{\mathrm{rel,med}}=256\widetilde T_H/(P_S\widetilde T_S)$.}
 \label{tab:mesh}
 \begin{tabular}
 {@{}lS[table-format=5.3]S[table-format=5.3]S[table-format=5.3]@{}}
 \toprule
 {\bfseries\boldmath Layout} & \numhead{\bfseries\boldmath Coarse} & \numhead{\bfseries\boldmath Fine} & \numhead{\bfseries\boldmath Large}\\\midrule
 S4   & 3480.06  & 37038.66 & \numdash\\
 S8   & 2133.69  & 21441.45 & \numdash\\
 S16  & 1219.02  & 11767.34 & 23700.93\\
 S32  & \bfseries 811.78
      & 7342.33 & 15253.50\\
 S64  & 1899.39 & 5799.78 & 10923.59\\
 S96  & \numdash
      & \bfseries 5109.62
      & 9448.28\\
 S128 & \numdash & 5521.32
      & \bfseries 9429.97\\
 H256 & 250.82 & 1699.00 & 3597.20\\
 \midrule
 Fastest tested spatial-only
 & \numhead{\bfseries S32} & \numhead{\bfseries S96} & \numhead{\bfseries S128}\\
 Speedup $s_{\rm med}$
 & \bfseries 3.24
 & \bfseries 3.01
 & \bfseries 2.62\\
 Rank-seconds ratio $C_{\mathrm{rel,med}}$
 & \bfseries 2.472
 & \bfseries 0.887
 & \bfseries 0.763\\
 \bottomrule
 \end{tabular}
\end{table}
Larger meshes provide more spatial computational
work per equation and allow spatial parallelization
to make effective use of more MPI ranks.
The fastest tested spatial-only configuration shifts
from S32 to S96 and S128 as mesh resolution increases.
This extends the effective range of spatial
parallelization.
Consequently, the speedup of the fixed H256
configuration relative to the spatial reference
decreases from 3.24 to 3.01 and 2.62.

However, the rank-count ratio between H256 and
the spatial reference also decreases from 8 to
2.67 and 2.
This reduction outweighs the decrease in speedup.
The rank-seconds ratio therefore improves from
2.472 to 0.887 and 0.763.
A larger speedup does not necessarily imply
better resource efficiency.
These results highlight the importance of selecting
spatial and species-space parallel resources
according to the computational workload.

\FloatBarrier

\subsection{Group Allocation and Solver Configuration}
\label{sec:efficiency}

The preceding results identify equation chain length and per-equation service time as two factors governing acceleration. We examine how group allocation and linear-solver settings affect these factors.

\begin{figure}[!htbp]
 \centering
 \includegraphics[width=.94\textwidth,height=.60\textheight,keepaspectratio]{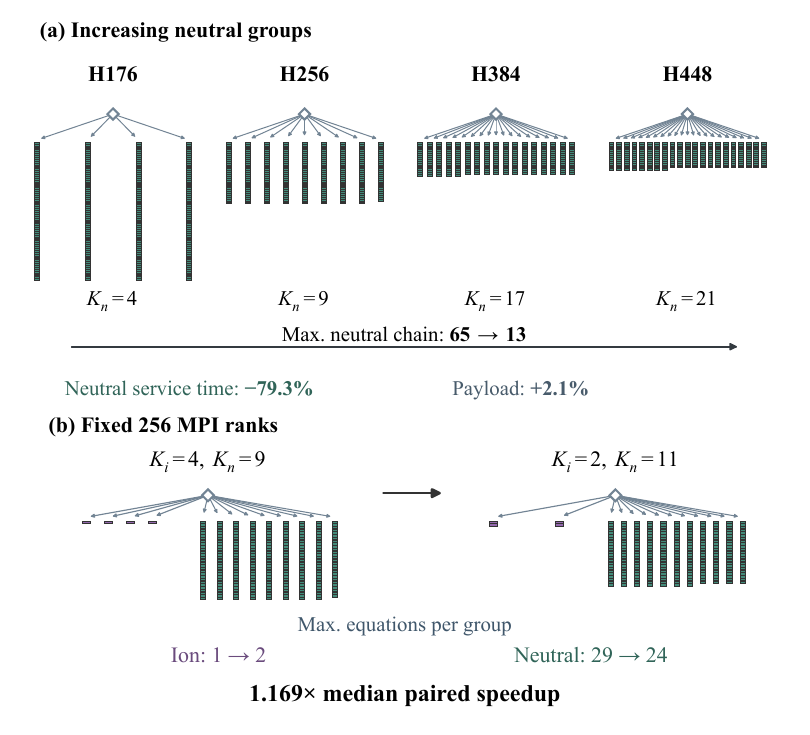}
 \caption{Group allocation for the 267-species transport
 workload on the Fine mesh with SOR (64) and $p_x=16$.
 (a) Increasing species-space concurrency by adding
 neutral groups and computational resources.
 The maximum neutral equation count per group decreases
 from 65 to 13. The 79.3\% reduction is in maximum
 cumulative neutral service over ranks; the 2.1\% increase
 is in application-level payload summed over sending ranks.
 Both changes are based on unpaired measurements of H176 and H448.
 (b) Redistribution of ion and neutral groups at a fixed
 total of 256 MPI ranks, with maximum ion and neutral
 assignments changing from 1/29 to 2/24.
 Diamonds denote chemistry groups, unweighted edges
 indicate chemical-source delivery, and equal-height
 blocks represent assigned equations.
 The speedup of 1.169 in (b) is the median of three
 paired ratios reported in Table~\ref{tab:group_pairs}.}
 \label{fig:v3grouping}
\end{figure}

\noindent\textbf{Effect of the number of species groups.}
To shorten the dominant chain, Figure~\ref{fig:v3grouping}(a) increases $K_n$ from 4 to 21 at fixed $K_i=4$ and $p_x=16$, giving 176, 256, 384 and 448 ranks. The maximum neutral chain decreases from 65 to 13 equations, and Table~\ref{tab:resources} gives a reduction in median wall-clock time of 70.8\% (3424.02 to 1000.26~s). Unpaired H176 and H448 measurements show a 79.3\% reduction in maximum cumulative neutral service, with messages increasing 7.9\% (27.604 to 29.790 million) and payload only 2.1\% (352.622 to 360.114~GB; $1~\mathrm{GB}=10^9$ bytes).

As predicted by Eqs.~\eqref{eq:packetcount-current} and~\eqref{eq:payload-current}, the dominant species-wise source and density transfers are unchanged at fixed species count, $K_i$ and spatial partition. Additional traffic comes from boundary-potential distribution and wall current contributions from each group. Thus greater neutral concurrency can substantially shorten the dominant chain with limited additional traffic.

\medskip
\noindent\textbf{Resource allocation at fixed rank count.}
The preceding comparison adds resources. To test whether redistribution alone improves performance, at fixed 256 ranks and $p_x=16$, reallocating two ion groups to neutrals changes $(K_i,K_n)$ from $(4,9)$ to $(2,11)$ (Fig.~\ref{fig:v3grouping}(b)). Maximum ion and neutral assignments change from 1/29 to 2/24. Median maximum cumulative neutral service decreases from 1290.42 to 1079.12~s, while ion service increases from 82.97 to 125.05~s. The neutral saving outweighs the increased ion workload in the overall measurements (Table~\ref{tab:group_pairs}).

\begin{table}[!htbp]
 \centering
 \small
 \caption{Paired comparisons of group allocations at
 a fixed total of 256 MPI ranks.
 Speedup and rank-seconds ratio are evaluated relative
 to the allocation $(K_i,K_n)=(4,9)$.
 The last row reports medians of the three within-pair
 ratios, computed before display rounding.}
 \label{tab:group_pairs}

 % BEGIN GENERATED BLOCK: table_group_pairs
 \begin{tabular}
 {@{}lS[table-format=4.2]S[table-format=4.2]
 S[table-format=1.3]S[table-format=1.3]@{}}
 \toprule
 {\bfseries\boldmath Pair} & \numhead{\bfseries\boldmath $(4,9)$ time (s)} & \numhead{\bfseries\boldmath $(2,11)$ time (s)} & \numhead{\bfseries\boldmath Speedup} & \numhead{\bfseries\boldmath Rank-seconds ratio}\\\midrule
 1 & 1839.88 & 1562.35 & 1.178 & 0.849\\
 2 & 1692.05 & 1504.62 & 1.125 & 0.889\\
 3 & 1697.73 & 1452.26 & 1.169 & 0.855\\
  \midrule
 \textbf{Median} & \numdash & \numdash
 & \bfseries 1.169 & \bfseries 0.855\\
 \bottomrule
 \end{tabular}
 % END GENERATED BLOCK: table_group_pairs

\end{table}
All three pairs improve wall-clock time: the median paired speedup is \GroupPairedRatio{}, with cost ratio 0.855 (14.5\% time and cost reduction). Messages and payload decrease by only 0.34\% and 0.36\%, indicating that work redistribution is the main source of improvement.

With $G=14$ and $p_x=16$ fixed, Eq.~\eqref{eq:packetcount-current} predicts $2p_x\times2=64$ fewer messages per timestep for two fewer ion groups. Across 1500 steps plus initial potential delivery, the reduction is 96,064 messages, matching measurements. For the payload in Eq.~\eqref{eq:payload-current}, the field extent including halos is
\[
 \sum_x M_x
 =
 126[390+2(16-1)]
 =
 52{,}920.
\]
Including initial delivery and all 1500 timesteps gives the predicted payload reduction
\[
 8\times2\times52{,}920\times1501
 =
 1{,}270{,}926{,}720~\mathrm{bytes}.
\]
This exactly matches the measured difference. Thus the model reproduces the allocation-dependent change in traffic. Under Eq.~\eqref{eq:criticalpath}, increased ion service affects electron energy through intermediate positive-ion wall-density arrival, not as an additive overall cost. The improvement demonstrates that balancing equation counts alone is insufficient: allocation should account for equation costs and the completion times of dependent equations.

\medskip
\noindent\textbf{Effect of linear-solver configuration.}
Whereas group redistribution shortens the dominant equation chain, linear-solver settings can reduce the cost of individual equations and change spatial scaling. Table~\ref{tab:sensitivity} compares absolute wall-clock times for four preconditioner settings at fixed parallel configurations.

\begin{table}[!htbp]
 \centering
 \small
 \caption{Effect of preconditioner settings on
 wall-clock time for the 267-species transport
 workload on the Fine mesh over five RF cycles.
 SOR ($m$) denotes $m$ local symmetric sweeps per
 preconditioner application.
 Times are configuration medians.
 H256 uses $(K_i,K_n,p_x)=(4,9,16)$.
 With ILU, S32 and H256 each have three observations;
 with SOR (64), H256 has four observations.
 Other entries have one observation.
 The ILU measurements in this table are obtained from
 the fixed-configuration comparisons and exclude the
 subsequent S32 measurements used in the paired
 comparisons in Fig.~\ref{fig:solvercomparison}.
 Bold times are the minima within each layout column.}
 \label{tab:sensitivity}

 % BEGIN GENERATED BLOCK: table_sensitivity
 \begin{tabular}
 {@{}lS[table-format=4.2]S[table-format=4.2]S[table-format=4.2]@{}}
 \toprule
 {\bfseries\boldmath Preconditioner} & \numhead{\bfseries\boldmath S32 (s)} & \numhead{\bfseries\boldmath S64 (s)} & \numhead{\bfseries\boldmath H256 (s)}\\\midrule
 ILU      & \bfseries 2509.45 & \bfseries 3073.85 & \bfseries 668.93\\
 SOR (24) & 4286.17 & 4076.86 & 1059.72\\
 SOR (36) & 5188.94 & 4512.96 & 1226.39\\
 SOR (64) & 7342.33 & 5799.78 & 1699.00\\
 \bottomrule
 \end{tabular}
 % END GENERATED BLOCK: table_sensitivity

\end{table}
ILU gives the shortest wall-clock time in all three configurations, while increasing the number of SOR sweeps increases runtime. For H256, ILU reduces the median time from 1699.00~s with SOR (64) to 668.93~s.

\begin{figure}[!htbp]
 \centering
 \includegraphics[width=.94\textwidth,height=.60\textheight,keepaspectratio]{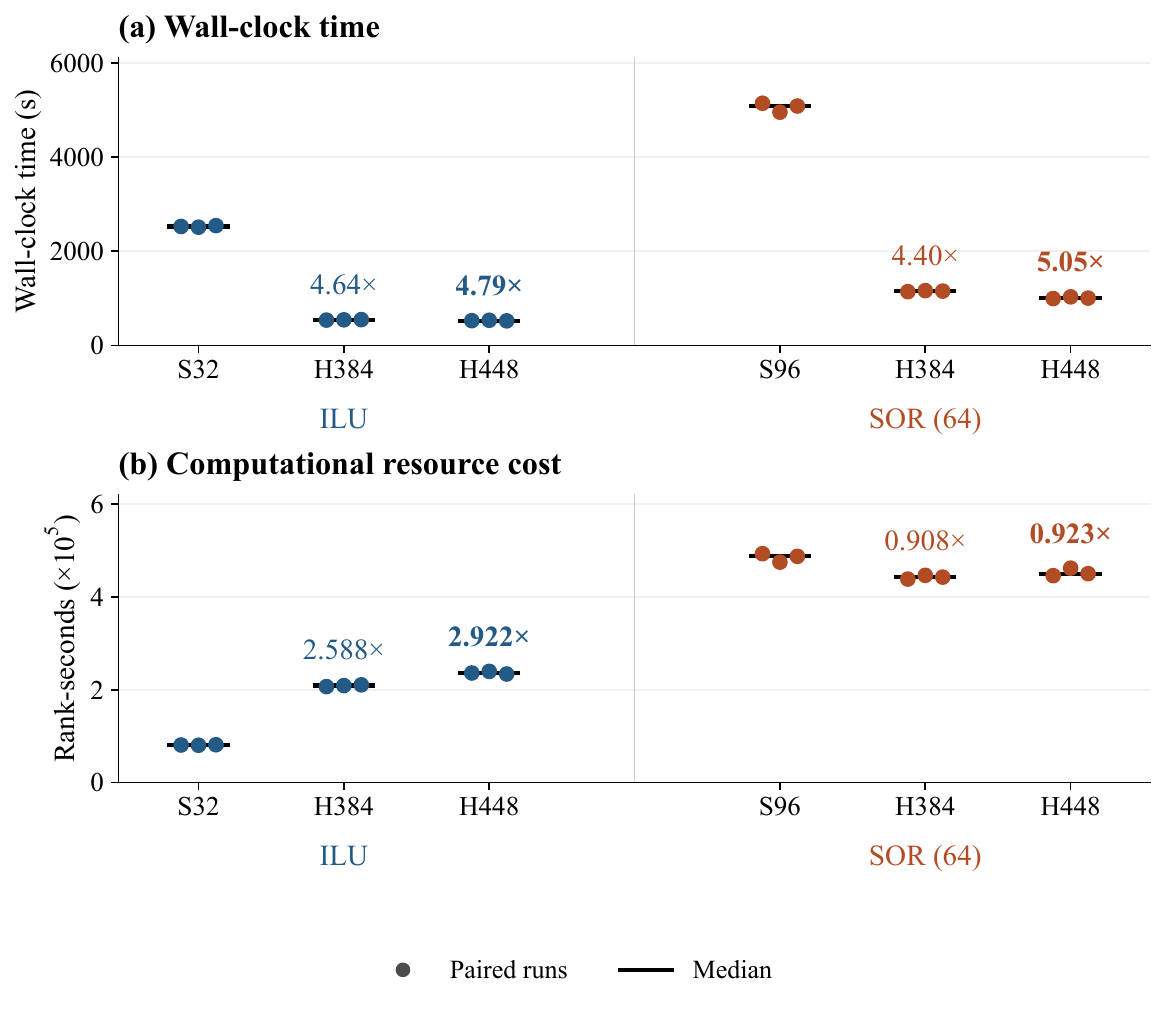}
 \caption{Comparison of SOR (64) and ILU for the
 267-species transport workload on the Fine mesh
 over five RF cycles.
 (a) Wall-clock time and (b) rank-seconds cost.
 Filled circles represent the three paired measurements
 for each configuration, and black bars indicate
 their medians.
 Annotated speedups and resource-cost ratios are
 medians of three paired ratios, using the fastest
 tested spatial-only reference for each preconditioner:
 S32 for ILU and S96 for SOR (64).
 Measurements for different preconditioners are
 conducted in separate resource allocations.}
 \label{fig:solvercomparison}
\end{figure}

To determine whether species-space parallelism remains effective with a more efficient preconditioner, further ILU scaling tests cover 16--96 spatial-only and 176--448 species-space ranks. The fastest tested spatial-only configuration changes from S96 with SOR (64) to S32 with ILU. H384 and H448 are selected with S32 for three independent paired comparisons. Figure~\ref{fig:solvercomparison} presents the three paired measurements for each configuration and the corresponding performance ratios relative to the fastest tested spatial-only reference for each preconditioner.

The three ILU paired comparisons give median times of 2524.71~s (S32) and 526.94~s (H448), with a median paired speedup of 4.79 (range 4.69--4.87) and a median paired rank-seconds ratio of 2.922. H384 achieves a median time of 544.15~s, with corresponding paired ratios of 4.64 and 2.588. H384 offers a lower-cost alternative with a similar runtime.

At 448 ranks, ILU reduces the median wall-clock time from 1005.05 to 526.94~s and the absolute resource cost from $4.503\times10^5$ to $2.361\times10^5$ rank-seconds. These are medians of separate sets of three observations; paired ratios are calculated only within each preconditioner. The faster ILU spatial-only reference also uses fewer ranks (S32 instead of S96), so the median paired rank-seconds ratio increases from 0.923 to 2.922 despite the lower absolute cost. Thus solver efficiency and resource allocation must be considered together when minimizing runtime or resource cost.

\FloatBarrier

\subsection{Communication and Performance Bottlenecks}
\label{sec:mechanisms}

Shortening equation chains reduces transport time but cannot remove the dependencies between equations. To identify the remaining bottlenecks, we examine independent timing and communication profiles with the reference SOR (64) setting.

\begin{figure}[!htbp]
 \centering
 \includegraphics[width=.94\textwidth,height=.60\textheight,keepaspectratio]{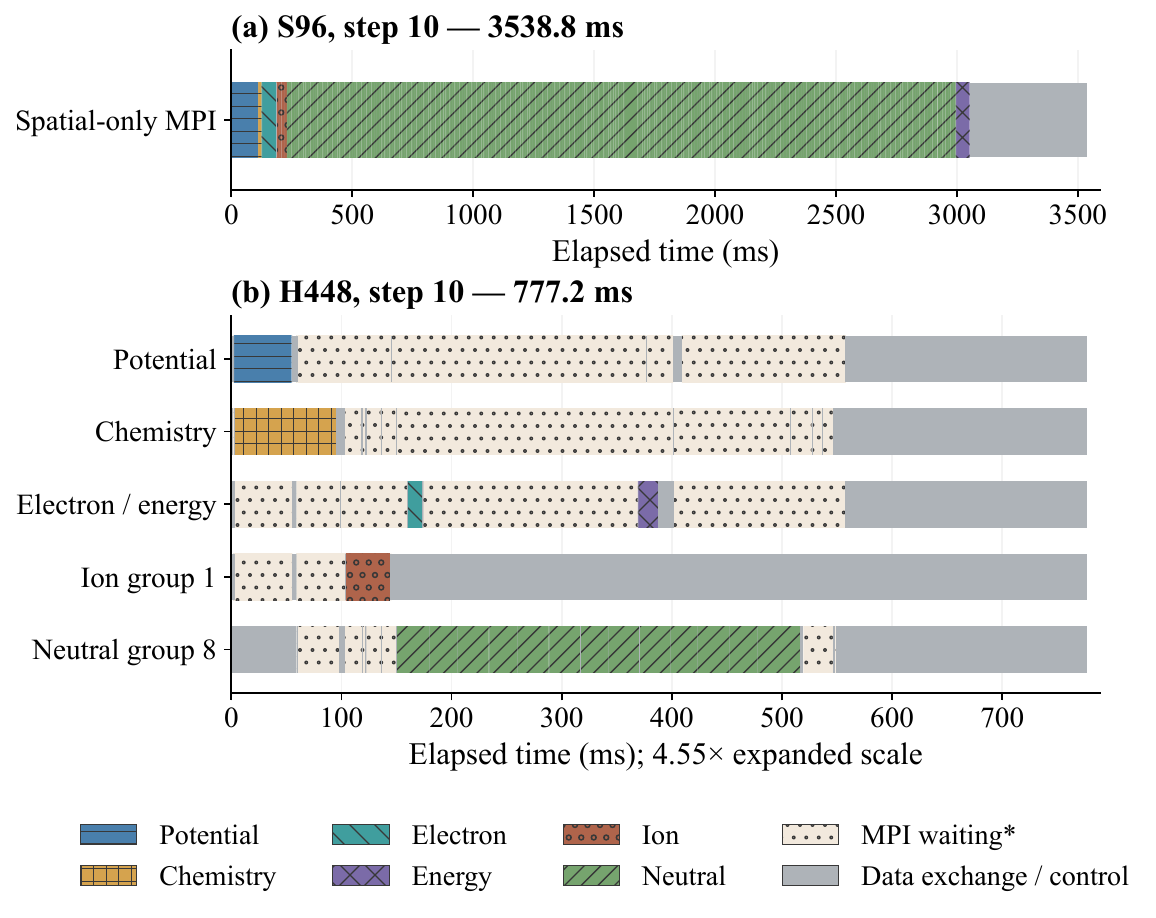}
 \caption{Measured execution timelines for timestep 10
 of the independent 96-rank spatial-only (S96) and
 448-rank species-space (H448) profiles.
 The timestep lies outside the RF-cycle boundaries,
 and both configurations use the same logical timestep
 start and end points. Elapsed time is measured
 from timestep entry.
 (a) Rank 0 of S96.
 (b) Ranks with spatial index $x=0$ in the displayed
 H448 groups, with the time scale expanded by
 a factor of 4.55.
 Bars represent exclusive timing components within
 each displayed rank.
 MPI waiting intervals (*) include completion waits
 for packet send and receive requests, including waiting
 for the sender to initiate the transfer, as well as
 MPI progress and data transfer.
 The displayed neutral rank belongs to the group
 selected in Fig.~\ref{fig:bestbreakdown}.
 The representative ranks have a maximum clock
 uncertainty bound of 0.071~ms.}
 \label{fig:timelines}
\end{figure}

\noindent\textbf{Concurrent execution and critical path.}
Figure~\ref{fig:timelines} compares the execution schedules of S96 and H448 at timestep 10, with displayed intervals of 3538.8 and 777.2~ms. In H448, the Poisson solve and chemical-source evaluation overlap by 52.44~ms (55.45~ms at timestep 150), followed by concurrent transport solves, consistent with Fig.~\ref{fig:path}. Electron energy still awaits intermediate electron and positive-ion wall densities, and updated states are exchanged for the next timestep.

As the neutral chain shortens, Poisson, electron energy and their data exchanges become increasingly important (Eq.~\eqref{eq:criticalpath} and Fig.~\ref{fig:equationcost}). The gray data exchange and control intervals in Fig.~\ref{fig:timelines} also occupy a substantial part of the displayed timestep. Adding more neutral groups yields diminishing benefits when other equations or subsequent operations determine the timestep duration. Even a small wall-density transfer can delay electron energy if its input arrives late, propagating to updated-state exchange and the next field solve.

\begin{figure}[!htbp]
 \centering
 \includegraphics[width=.94\textwidth,height=.60\textheight,keepaspectratio]{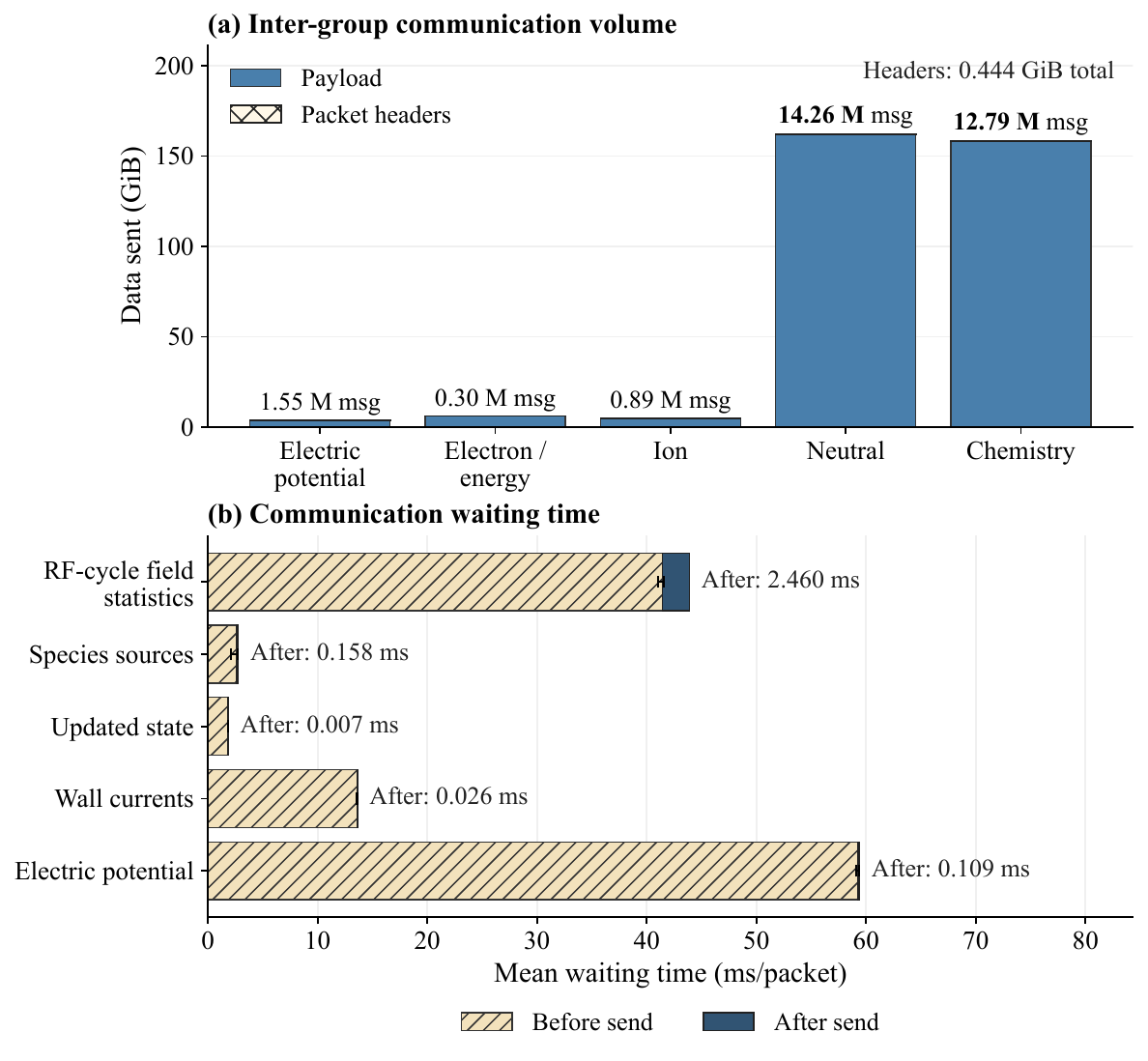}
 \caption{Independent communication profile of
 448-rank species-space MPI for the 267-species
 transport workload on the Fine mesh with SOR (64),
 over five RF cycles.
 (a) Application-level data sent by each equation group,
 including payload, packet headers and message counts,
 with GiB denoting $2^{30}$ bytes.
 (b) Mean receive waiting times for the five
 communication routes with the largest cumulative
 sampled waiting times.
 ``Before send'' (hatched) denotes the waiting time
 before the corresponding send operation begins.
 ``After send'' (solid) denotes the subsequent
 communication completion interval, with its mean
 value indicated.
 Error bars indicate the estimated uncertainty of cross-rank timing.
 RF-cycle field statistics include volume means and
 extrema of cycle-averaged species densities,
 electron temperature and potential.
 Details of the sampling and timing methods are
 provided in Appendix~\ref{app:communication}.}
 \label{fig:communicationcost}
\end{figure}

\medskip
\noindent\textbf{Communication volume and dependency-induced waiting.}
The exchange of physical quantities between equation groups
introduces additional communication in species-space MPI.
Figure~\ref{fig:communicationcost}(a) shows the communication
volume of H448 over five RF cycles.
The simulation involves 29.790 million application-level
messages, with 360.114~GB of payload and 0.477~GB of packet
headers.
The neutral and chemistry groups send 174.157 and
170.035~GB, respectively, accounting for 95.6\% of the
total payload.
Each transported species requires a chemical source field and sends its updated density field to chemistry. These transfers scale with species count and field size, as represented by the $2N_dM_x$ term in Eq.~\eqref{eq:payload-current}. Because 260 of the 265 transported species are neutrals, the neutral and chemistry groups account for most of the payload.

Over 1500 timesteps, the chemistry ranks spend an average of 1.94 and 3.65~s on data packing and unpacking, respectively, compared with 680.08~s waiting for incoming data. Chemistry requires updated species densities and electron temperature to evaluate sources for the next timestep. To determine whether the waiting occurs mainly before data are sent or during communication completion, we measure two parts of the receive waiting interval: the time spent waiting before send initiation and the remaining time until receive completion.

Figure~\ref{fig:communicationcost}(b) examines these
waiting intervals using 205,520 matched packet samples.
Electron and ion transport require the electric potential
to evaluate the drift fluxes.
The mean waiting time before potential transmission
begins is 59.282~ms, compared with only 0.109~ms
after send initiation.
Similarly, the density equations require chemical source
terms describing particle production and loss.
The corresponding waiting intervals are 2.608 and
0.158~ms.
For RF-cycle field statistics, 41.418~ms of the total
43.879~ms occurs before send initiation, including
the processing and reduction of plasma field data.

These results show that the dominant waiting times
on these communication routes occur before the required
data are sent.
Even when data transfer is efficient, a plasma equation
cannot proceed until its required physical quantities
are available.
For example, a delayed Poisson solution can postpone
charged-species transport, while delayed density updates
can postpone the evaluation of chemical sources for
the next timestep.
The interval after send initiation also includes MPI
progress and scheduling and therefore does not directly
represent network transfer time.
Appendix~\ref{app:communication}
describes the communication accounting and timing methods.

As the neutral equation chains become shorter, the
completion times of other coupled plasma equations
become increasingly important.
Reducing communication volume alone is therefore
insufficient to eliminate waiting between equation groups.
Computational resources should be allocated according
to both equation costs and numerical dependencies.
Species-space parallelism is beneficial when the time
saved by shorter sequential equation chains outweighs
the additional communication, waiting and any increase
in per-equation cost.

\FloatBarrier

% END SECTION: 05_results.tex

% BEGIN SECTION: 06_conclusions.tex
\section{Conclusions}
This work introduces species-space parallelism as an
additional parallel dimension for segregated multi-species
plasma fluid simulations.
The proposed MPI algorithm reorganizes sequential equation
solves into concurrent groups while preserving spatial
domain decomposition and the original discrete update.
Theoretical analysis establishes the numerical equivalence
of the two parallel methods under the conditions described
in Section~\ref{sec:algorithm}.
Numerical comparisons further confirm their consistency,
with relative differences of order $10^{-9}$ in electron
density, potential and electron temperature for the reactive
Ar/O$_2$ model and a maximum relative
difference of $1.44\times10^{-5}$ across the examined
performance configurations.

The principal advantage of species-space parallelism is
its ability to shorten sequential equation chains
beyond the effective range of spatial parallelization.
For the controlled 267-species workload, distributing
260 neutral equations among 21 groups reduces the maximum
equation chain length to 13.
Despite a 2.71-fold increase in per-equation service time,
the maximum cumulative neutral service time decreases
by a factor of 7.39.
This mechanism contributes to a median paired speedup
of 5.05 with a 7.7\% reduction in rank-seconds relative
to the fastest tested spatial-only configuration.

Efficient resource allocation requires balancing
computational costs rather than equation counts alone.
Redistributing groups at a fixed total of 256 MPI ranks
reduces wall-clock time by 14.5\%, with the communication
model accurately reproducing the measured changes in
message count and payload.
The ILU results further demonstrate that species-space
acceleration remains effective with a more efficient
preconditioner, achieving a median paired speedup of 4.79.
Although ILU reduces the absolute resource cost at 448 ranks,
the rank-seconds ratio rises to 2.922 relative to its faster
spatial-only reference.
Linear-solver efficiency and group allocation should
therefore be optimized jointly.

As the dominant equation chains shorten, further acceleration
is increasingly limited by coupled equation solves and waiting
for data from other equation groups. Future work will focus on
adaptive allocation of spatial and species-space resources
based on measured equation costs, dependency-aware scheduling
to improve computation and communication overlap, and
integration with GPU acceleration. The proposed algorithm
may also extend to other segregated multi-component fluid
and reaction--transport solvers whose equations can be solved
independently once their required inputs are available.

\section*{Data availability}
The data supporting the findings of this study are available from the corresponding authors upon reasonable request.
% END SECTION: 06_conclusions.tex

\section*{Declaration of generative AI and AI-assisted
technologies in the manuscript preparation process}

During the preparation of this work, the authors used
ChatGPT and Codex (OpenAI) to improve the clarity of the manuscript and to assist with coding. The authors reviewed and edited
the output as needed and take full responsibility for
the content of the published article.

\FloatBarrier
\appendix
\renewcommand{\thesection}{\Alph{section}}
\makeatletter
\def\@seccntformat#1{\ifstrequal{#1}{section}{Appendix~}{}\csname the#1\endcsname\@seccntDot\hskip 0.5em}
\makeatother
\numberwithin{equation}{section}
\numberwithin{table}{section}
\numberwithin{figure}{section}

% BEGIN SECTION: appendices.tex
\small
\setlength{\parskip}{0pt}
\renewenvironment{apptable}{\par\addvspace{4pt}\noindent\begin{minipage}{\linewidth}\centering\small}{\end{minipage}\par\addvspace{4pt}}
\section{Physical and numerical parameters}\label{app:specification}
\begin{apptable}
\captionof{table}{Physical parameters and boundary conditions.}\label{tab:appendix_physical}
\begin{tabularx}{\textwidth}{@{}L{.27\linewidth}Y@{}}\toprule
 {\bfseries\boldmath Quantity} & {\bfseries\boldmath Setting}\\\midrule
Background gas & Ar/O$_2$ = 80/20; 13.33~Pa; 300~K\\
Domain & Axisymmetric; radial and axial extents 0.1016~m\\
Electrodes & $z=0.0381$ and 0.0635~m; metal radius 0.0508~m; insulating annuli end at radius 0.0523~m\\
Base mesh & 5460 total cells, 4812 active; material interfaces aligned with mesh faces\\
RF excitation & Lower electrode: $75\sin(2\pi f_{\rm RF}t)$~V; $f_{\rm RF}=13.56$~MHz; other metal surfaces and shielding grounded\\
Insulating surfaces & $C_d=1.859382\times10^{-11}/0.0127$~F\,m$^{-2}$; zero reference potential and initial surface charge\\
Secondary emission & Positive-ion yield 0.01; no emission from negative ions\\
Neutral wall condition & Zero wall density for reactive and passive transported neutrals\\
Initial electron state & $T_e=46416$~K; $w_e=3n_ek_BT_e/2$\\
\bottomrule\end{tabularx}\end{apptable}

For $N_p$ passive neutrals ($j=0,\ldots,N_p-1$), the initial densities (m$^{-3}$) and diffusivities (m$^2$/s) are
\[
 n_j(0)=10^{12}(1+j/100),\qquad
 D_j=0.13300221608225016[1+(j\bmod8)/8].
\]
They have zero charge and chemical source, constant transport coefficients and admissible densities in $[0,10^{22}]$~m$^{-3}$.
\begin{apptable}
\captionof{table}{Initial species densities and transport coefficients. Ar and O$_2$ are fixed backgrounds.}
\label{tab:appendix_species}
\begin{tabular}{@{}lS[table-format=1.5e2]S[table-format=4.7]S[table-format=3.5]@{}}\toprule
 {\bfseries\boldmath Species} & \numhead{\bfseries\boldmath $n_s(0)$ (m$^{-3}$)} & \numhead{\bfseries\boldmath $D_s$ (m$^2$/s)} & \numhead{\bfseries\boldmath $\mu_s$ (m$^2$/(V s))}\\\midrule
$e$ & 1e13 & 1500.54 & 750.272\\
$\mathrm{Ar}$ & 2.57507e21 & \numdash & \numdash\\
$\mathrm{O}_2$ & 6.43767e20 & \numdash & \numdash\\
$\mathrm{Ar}^+$ & 8.08e12 & 0.0294686 & 1.13991\\
$\mathrm{O}_2^+$ & 1.919e12 & 0.0432189 & 1.67181\\
$\mathrm{O}^+$ & 1.01e11 & 0.0432189 & 1.67181\\
$\mathrm{O}^-$ & 1e11 & 0.0406664 & 1.57307\\
$\mathrm{Ar}^*$ & 5e16 & 0.133002 & \numdash\\
$\mathrm{O}(^3P)$ & 1e12 & 0.202238 & \numdash\\
$\mathrm{O}(^1D)$ & 1e12 & 0.202238 & \numdash\\
$\mathrm{O}_2(a^1\Delta)$ & 1e12 & 0.197697 & \numdash\\
\bottomrule
\end{tabular}\end{apptable}
\begin{apptable}
\captionof{table}{Numerical settings shared by both MPI methods. BiCGStab denotes the biconjugate gradient stabilized method; SOR and ILU are PETSc preconditioning choices.}\label{tab:settings}
\begin{tabularx}{\textwidth}{@{}L{.30\linewidth}Y@{}}\toprule
 {\bfseries\boldmath Quantity} & {\bfseries\boldmath Setting}\\\midrule
Performance timestep & $2.458210422812\times10^{-10}$~s; 5 RF, 1500 steps\\
Verification timestep & $4.916420845624\times10^{-10}$~s; 10 RF, 1500 steps\\
Initial state / steps & Cold initialization; RF endpoints aligned\\
Default convergence & Relative tolerance $10^{-10}$; at most 1000 iterations\\
Density tolerance & $10^{-13}$ for e, O$^+$, O$^-$ and passive transport\\
Potential & GMRES; algebraic multigrid; preconditioner reuse\\
Electron density & BiCGStab; block Jacobi; local ILU\\
Ion / neutral density & GMRES; 64 local symmetric SOR sweeps, one global iteration, $\omega=1$; sensitivity comparisons use ILU or SOR with 24/36 sweeps\\
Electron energy & BiCGStab; additive Schwarz; local ILU; diagonal scaling\\
Restart / overlap & GMRES restart 100; Schwarz overlap 1\\
Electron temperature bounds ($k_BT_e/e$) & $0.02\leq k_BT_e/e\leq200$~eV; strict rate-table bounds\\
\bottomrule\end{tabularx}\end{apptable}

\paragraph{Reaction rates}\label{app:chemistry}
The rate tables for electron-impact reactions R01--R15 are based on cross sections from the Phelps database of LXCat~\cite{lxcatPhelps}, with rate coefficients obtained using BOLSIG+~\cite{pitchford2005}. The dissociation channels R13--R15 and their product assignments are consistent with the oxygen reaction sets in Refs.~\cite{derzsi2016,vass2020}. R01--R15 use 81-point rate tables as functions of mean electron energy. The reaction set for R16--R38 is adapted from Table~2.2 of Ref.~\cite{gao2024}. The rate expressions used in the present simulations are specified in Table~\ref{tab:reaction-mechanism}. R16--R38 use
\begin{equation}
 k_a=A_a T_K^{b_a}\exp(-E_a/T_{\rm eV}),\qquad
 T_{\rm eV}=k_BT_K/e.
 \label{eq:sirate}
\end{equation}
Here $A_a$, $b_a$ and $E_a$ are the prefactor, temperature exponent and activation energy; $T_K=T_e$ for R16--R19 and $T_K=T_g$ for R20--R38 (kelvin).
\begingroup\footnotesize\setlength{\tabcolsep}{3pt}\renewcommand{\arraystretch}{0.96}\setlength{\LTcapwidth}{\textwidth}
\begin{longtable}{@{}lL{.37\textwidth}S[table-format=1.5e-2]S[table-format=-1.1]S[table-format=1.1]S[table-format=-2.3]@{}}
\caption{Ar/O$_2$ reaction mechanism. Binary rate coefficients are in m$^3$/s; the prefactor $A_a$ also carries K$^{-b_a}$.}\label{tab:reaction-mechanism}\\
\toprule
 {\bfseries\boldmath ID} & {\bfseries\boldmath Reaction} & \numhead{\bfseries\boldmath $A$ or rate} & \numhead{\bfseries\boldmath $b$} & \numhead{\bfseries\boldmath $E_a$ (eV)} & \numhead{\bfseries\boldmath $\Delta\varepsilon_a$ (eV)}\\\midrule\endfirsthead
\toprule
 {\bfseries\boldmath ID} & {\bfseries\boldmath Reaction} & \numhead{\bfseries\boldmath $A$ or rate} & \numhead{\bfseries\boldmath $b$} & \numhead{\bfseries\boldmath $E_a$ (eV)} & \numhead{\bfseries\boldmath $\Delta\varepsilon_a$ (eV)}\\\midrule\endhead\bottomrule\endfoot\endlastfoot
R01 & $e + \mathrm{Ar}\rightarrow 2e + \mathrm{Ar}^+$ & \numhead{Tabulated} & \numdash & \numdash & -15.76\\
R02 & $e + \mathrm{Ar}\rightarrow e + \mathrm{Ar}^*$ & \numhead{Tabulated} & \numdash & \numdash & -11.5\\
R03 & $e + \mathrm{O}_2\rightarrow 2e + \mathrm{O}_2^+$ & \numhead{Tabulated} & \numdash & \numdash & -12.07\\
R04 & $e + \mathrm{O}_2\rightarrow \mathrm{O}(^3P) + \mathrm{O}^-$ & \numhead{Tabulated} & \numdash & \numdash & -4.2\\
R05 & $e + \mathrm{O}_2\rightarrow e + \mathrm{O}_2(a^1\Delta)$ & \numhead{Tabulated} & \numdash & \numdash & -0.977\\
R06 & $e + \mathrm{O}_2\rightarrow e + \mathrm{O}_2$ & \numhead{Tabulated} & \numdash & \numdash & -0.02\\
R07 & $e + \mathrm{O}_2\rightarrow e + \mathrm{O}_2$ & \numhead{Tabulated} & \numdash & \numdash & -0.19\\
R08 & $e + \mathrm{O}_2\rightarrow e + \mathrm{O}_2$ & \numhead{Tabulated} & \numdash & \numdash & -0.38\\
R09 & $e + \mathrm{O}_2\rightarrow e + \mathrm{O}_2$ & \numhead{Tabulated} & \numdash & \numdash & -0.57\\
R10 & $e + \mathrm{O}_2\rightarrow e + \mathrm{O}_2$ & \numhead{Tabulated} & \numdash & \numdash & -0.75\\
R11 & $e + \mathrm{O}_2\rightarrow e + \mathrm{O}_2$ & \numhead{Tabulated} & \numdash & \numdash & -1.63\\
R12 & $e + \mathrm{O}_2\rightarrow e + \mathrm{O}_2$ & \numhead{Tabulated} & \numdash & \numdash & -4.5\\
R13 & $e + \mathrm{O}_2\rightarrow e + 2\mathrm{O}(^3P)$ & \numhead{Tabulated} & \numdash & \numdash & -6\\
R14 & $e + \mathrm{O}_2\rightarrow e + \mathrm{O}(^3P) + \mathrm{O}(^1D)$ & \numhead{Tabulated} & \numdash & \numdash & -8.4\\
R15 & $e + \mathrm{O}_2\rightarrow e + 2\mathrm{O}(^1D)$ & \numhead{Tabulated} & \numdash & \numdash & -9.97\\
R16 & $e + \mathrm{O}_2^+\rightarrow 2\mathrm{O}(^3P)$ & 8.3979e-12 & -0.7 & 0 & 0\\
R17 & $e + \mathrm{O}_2^+\rightarrow \mathrm{O}(^3P) + \mathrm{O}(^1D)$ & 6.21445e-12 & -0.7 & 0 & 0\\
R18 & $e + \mathrm{O}^+\rightarrow \mathrm{O}(^1D)$ & 5.3e-19 & -0.5 & 0 & 0\\
R19 & $e + \mathrm{O}^-\rightarrow \mathrm{O}(^3P) + 2e$ & 2.09976e-16 & -0.5 & 3.4 & 0\\
R20 & $\mathrm{Ar}^+ + \mathrm{O}_2\rightarrow \mathrm{O}_2^+ + \mathrm{Ar}$ & 5.1e-17 & 0 & 0 & 0\\
R21 & $\mathrm{Ar}^+ + \mathrm{O}(^3P)\rightarrow \mathrm{O}^+ + \mathrm{Ar}$ & 6.4e-18 & 0 & 0 & 0\\
R22 & $\mathrm{O}^+ + \mathrm{O}(^3P)\rightarrow \mathrm{O}(^3P) + \mathrm{O}^+$ & 1.0e-15 & 0 & 0 & 0\\
R23 & $\mathrm{O}_2^+ + \mathrm{O}_2\rightarrow \mathrm{O}_2 + \mathrm{O}_2^+$ & 1.0e-15 & 0 & 0 & 0\\
R24 & $\mathrm{O}^+ + \mathrm{O}_2\rightarrow \mathrm{O}(^3P) + \mathrm{O}_2^+$ & 1.0e-17 & 0 & 0 & 0\\
R25 & $\mathrm{O}^- + \mathrm{O}(^3P)\rightarrow \mathrm{O}_2 + e$ & 2.0e-16 & 0 & 0 & 0\\
R26 & $\mathrm{O}_2^+ + \mathrm{O}^-\rightarrow \mathrm{O}(^3P) + \mathrm{O}_2$ & 2.0e-13 & 0 & 0 & 0\\
R27 & $\mathrm{O}_2^+ + \mathrm{O}^-\rightarrow 3\mathrm{O}(^3P)$ & 1.0e-13 & 0 & 0 & 0\\
R28 & $\mathrm{O}^- + \mathrm{Ar}^+\rightarrow \mathrm{O}(^3P) + \mathrm{Ar}$ & 3.0e-13 & 0 & 0 & 0\\
R29 & $\mathrm{O}_2 + \mathrm{Ar}^*\rightarrow 2\mathrm{O}(^3P) + \mathrm{Ar}$ & 2.1e-16 & 0 & 0 & 0\\
R30 & $\mathrm{O}(^3P) + \mathrm{Ar}^*\rightarrow \mathrm{O}(^1D) + \mathrm{Ar}$ & 4.1e-17 & 0 & 0 & 0\\
R31 & $\mathrm{O}(^1D) + \mathrm{Ar}\rightarrow \mathrm{O}(^3P) + \mathrm{Ar}$ & 5.0e-19 & 0 & 0 & 0\\
R32 & $\mathrm{O}(^1D) + \mathrm{O}_2\rightarrow \mathrm{O}(^3P) + \mathrm{O}_2(a^1\Delta)$ & 1.6e-18 & 0 & 0 & 0\\
R33 & $\mathrm{O}(^1D) + \mathrm{O}(^3P)\rightarrow 2\mathrm{O}(^3P)$ & 8.0e-18 & 0 & 0 & 0\\
R34 & $\mathrm{O}(^1D) + \mathrm{O}_2\rightarrow \mathrm{O}(^3P) + \mathrm{O}_2$ & 4.8e-18 & 0 & 0 & 0\\
R35 & $\mathrm{O}_2(a^1\Delta) + \mathrm{Ar}\rightarrow \mathrm{O}_2 + \mathrm{Ar}$ & 1.0e-25 & 0 & 0 & 0\\
R36 & $\mathrm{O}_2(a^1\Delta) + \mathrm{O}(^3P)\rightarrow \mathrm{O}_2 + \mathrm{O}(^3P)$ & 2.0e-22 & 0 & 0 & 0\\
R37 & $\mathrm{O}_2(a^1\Delta) + \mathrm{O}_2\rightarrow 2\mathrm{O}_2$ & 3.0e-24 & 0 & 0 & 0\\
R38 & $2\mathrm{O}_2(a^1\Delta)\rightarrow 2\mathrm{O}_2$ & 9.0e-23 & 0 & 0 & 0\\
\bottomrule
\end{longtable}
\endgroup

The chemical energy source sums $e\Delta\varepsilon_a\mathcal R_a$ over the reactions in Table~\ref{tab:reaction-mechanism}; elastic electron--gas energy transfer is evaluated separately.

\section{Supplementary numerical verification}\label{app:numerical}
For electrons, O$^+$ and O$^-$, the matrix $A$ obtained by multiplying each cell equation in Eq.~\eqref{eq:densityfv} by $\Delta t/V_K$ satisfies the nonnegativity conditions
\[
 A_{KL}\leq0\quad(K\ne L),\qquad
 \sum_K V_K A_{KL}/V_L\geq1.
\]
These conditions make $\operatorname{diag}(V_K)A$ a strictly column-diagonally dominant nonsingular M-matrix, so a nonnegative right-hand side gives a nonnegative density solution.

To prevent chemical losses exceeding the available density, the cellwise source limiter is
\begin{equation}
 \alpha=\min\left(1,\min_{s:S_s^n<0}\frac{n_s^n}{-\Delta t S_s^n}\right).
 \label{eq:alpha}
\end{equation}
Here $n_s^n$ and $S_s^n$ are the density and chemical source at step entry. The minimum covers dynamic species; $\alpha=1$ if no source is negative. Scaling chemical sources, reservoir exchanges and chemical energy exchange by the same factor preserves linear stoichiometric invariants. The independent verification runs give $\alpha=1$.

\noindent\textbf{Numerical verification.}
Conservation residuals are calculated as the change in the stored quantity minus the integrated source and flux contributions, divided by the sum of the absolute magnitudes of these terms. Axisymmetric integrals are per radian; surface charges are compared on matching faces.
\begin{apptable}
\captionof{table}{Independent Ar/O$_2$ verification: $42\times130$ mesh, 10 RF, 1500 steps, sequential preparation and original solver settings.}\label{tab:verification}
\setlength{\tabcolsep}{5pt}
\begin{tabular}{@{}lS[table-format=1.1e-2]S[table-format=1.1e-2]@{}}\toprule
 {\bfseries\boldmath Species-space / spatial-only ranks} & \numhead{\bfseries\boldmath Max. discrepancy} & \numhead{\bfseries\boldmath Cycle residual}\\\midrule
5 / 1 & 0 & 0\\
16 / 2 (same partition) & 2.1e-10 & 5.8e-15\\
16 / 16 (same resources) & 7.8e-8 & 2.0e-8\\\bottomrule
\end{tabular}\end{apptable}

Table~\ref{tab:verification} uses $(K_i,K_n,p_x)=(1,1,1)$ or $(3,2,2)$ for five or sixteen ranks, respectively. In the latter case, ion groups are (Ar$^+$, O$^-$), O$_2^+$ and O$^+$; neutral groups are (Ar$^*$, O($^1D$)) and (O($^3P$), O$_2(a^1\Delta)$). The maximum discrepancy covers fields, surface and accumulated outputs.
\begin{apptable}
\captionof{table}{Concurrent preparation verification across the first RF boundary (separate from performance tests).}\label{tab:concurrent_verification}
\begin{tabularx}{\textwidth}{@{}L{.46\linewidth}Y@{}}\toprule
 {\bfseries\boldmath Quantity} & {\bfseries\boldmath Setting}\\\midrule
Workloads & 11-species reactive core; 19 species (eight passive neutrals)\\
Extension test & 301 timesteps; $\Delta t=2.458210422812\times10^{-10}$~s\\
Field difference: sequential vs. concurrent & 0\\
Max. difference vs. spatial-only MPI & $4.06\times10^{-7}$\\
Max. step residual & $5.85\times10^{-8}$\\
\bottomrule\end{tabularx}\end{apptable}
\par\addvspace{8pt}\noindent\begin{minipage}{\linewidth}\centering
\includegraphics[width=.88\linewidth,height=.42\textheight,keepaspectratio]{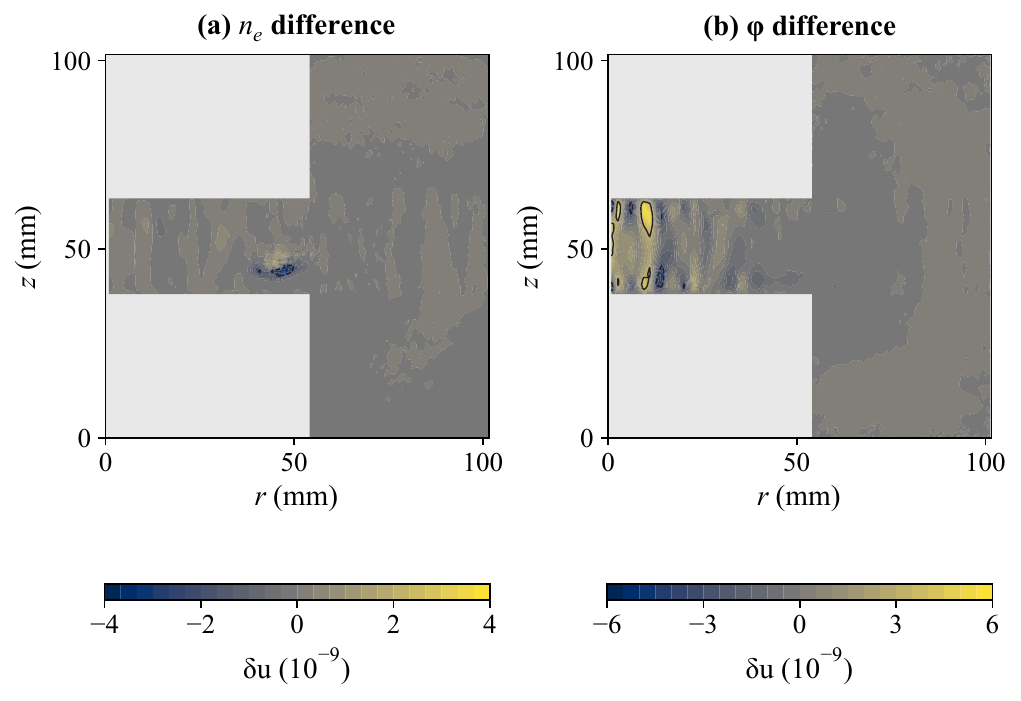}
\captionof{figure}{Signed differences in electron density and potential between H176 $(K_i,K_n,p_x)=(4,4,16)$ and S32 at $t=5T_{\rm RF}$: $(u_H-u_S)/\max_K|u_{S,K}|$. Dashed and solid contours denote negative and positive values, respectively.}\label{fig:equivalencecontours}
\end{minipage}\par\addvspace{8pt}

Performance runs omit the additional conservation diagnostics.

\section{MPI communication and performance measurement}\label{app:communication}
\begin{apptable}
\captionof{table}{MPI operations and communicators.}\label{tab:mpiimplementation}
\begin{tabularx}{\linewidth}{@{}Y L{.38\linewidth} c@{}}\toprule
 {\bfseries\boldmath Operation} & {\bfseries\boldmath MPI function} & {\bfseries\boldmath Communicator}\\\midrule
Group construction & \texttt{MPI\_Comm\_split} & World\\
Layout checks & \texttt{MPI\_Allreduce} & $\mathcal X_x$\\
Coupling data exchange & \texttt{MPI\_Isend/Irecv} & $\mathcal X_x$\\
Boundary potential & \texttt{MPI\_Isend} & $\mathcal X_x$\\
Constants and wall map & \texttt{MPI\_Bcast} & $\mathcal X_x$\\
Spatial halos & \texttt{MPI\_Sendrecv} & $\mathcal S_c$\\
Matrix row offsets & \texttt{MPI\_Allgather} & $\mathcal S_c$\\
Matrix assembly and solve & PETSc / \texttt{KSPSolve} & $\mathcal S_c$\\\bottomrule
\end{tabularx}
\end{apptable}

Each packet consists of a 32-byte header and a payload. Both messages are completed before the data are used or buffers reused.
\begin{apptable}
\captionof{table}{Application-level message counts for SOR (64). The step model uses Eq.~\eqref{eq:packetcount-current} over 1500 steps.}\label{tab:countscope}
\begin{tabular}{@{}lS[table-format=2.0]S[table-format=8.0,group-digits=integer]S[table-format=8.0,group-digits=integer]S[table-format=6.0,group-digits=integer]@{}}\toprule
 {\bfseries\boldmath Layout} & \numhead{\bfseries\boldmath $K_n$} & \numhead{\bfseries\boldmath Step model} & \numhead{\bfseries\boldmath Measured total} & \numhead{\bfseries\boldmath Outside model}\\\midrule
H176 & 4 & 27312000 & 27603936 & 291936\\
H256 & 9 & 27792000 & 28237216 & 445216\\
H384 & 17 & 28560000 & 29267104 & 707104\\
H448 & 21 & 28944000 & 29789728 & 845728\\\bottomrule
\end{tabular}
\end{apptable}

The step model uses $p_x=16$, $K_i=4$, $N_d=265$, $N_i=4$ and $N_{i,+}=3$. Measured totals also include communication outside regular timesteps. Both counts exclude spatial halo exchange, MPI collectives and PETSc internal communication. Open MPI uses \texttt{ob1}, shared memory and TCP, with \texttt{han}/\texttt{hcoll} disabled.

\noindent\textbf{Profiling measurements.}
The profiling runs and their controls are separate from the main performance measurements.
\begin{apptable}
\captionof{table}{Equation-service and timeline measurements (Figs.~\ref{fig:bestbreakdown} and~\ref{fig:timelines}).}\label{tab:profile_settings}
\begin{tabularx}{\textwidth}{@{}L{.36\linewidth}Y@{}}\toprule
 {\bfseries\boldmath Quantity} & {\bfseries\boldmath Setting}\\\midrule
Configurations / solver & S96 and H448; SOR (64)\\
Allocation & 14 exclusive nodes\\
Simulation interval & Five RF cycles\\
Cumulative / detailed timing & 1500 / first 301 timesteps\\
Selected steps & 10 and 150 (outside RF boundaries)\\
Clock uncertainty & 0.071~ms maximum; 0.067~ms for potential/chemistry\\
\bottomrule\end{tabularx}
\par\smallskip
\begin{tabularx}{\linewidth}{@{}Y S[table-format=+1.2e-2,retain-explicit-plus=true] S[table-format=+1.2e-2,retain-explicit-plus=true]@{}}\toprule
 {\bfseries\boldmath Measurement} & \numhead{\bfseries\boldmath S96} & \numhead{\bfseries\boldmath H448}\\\midrule
Profile vs. control time (\%) & +0.36 & +1.53\\
Max. field difference & 7.19e-10 & 1.30e-5\\\bottomrule
\end{tabularx}\end{apptable}

The relative timing change is $T_{\rm profile}/T_{\rm control}-1$, based on one profile and one control per configuration.
\begin{apptable}
\captionof{table}{Communication measurements (Fig.~\ref{fig:communicationcost}).}\label{tab:communication_profile_settings}
\begin{tabularx}{\textwidth}{@{}L{.32\linewidth}Y@{}}\toprule
 {\bfseries\boldmath Quantity} & {\bfseries\boldmath Setting}\\\midrule
Configuration / solver & H448; SOR (64); concurrent schedule\\
Simulation interval & Five RF cycles (1500 timesteps)\\
Communication counts & Full simulation\\
Matched packet samples & 205,520\\
Sampled timesteps & 1--10, 49--51, 64, 149--151, 166, 300 and 301\\
Waiting intervals & Before and after send initiation\\
\bottomrule\end{tabularx}\end{apptable}

Cross-rank timestamps are corrected for clock offsets. Timing uncertainties include calibration uncertainty and clock drift and are shown in Fig.~\ref{fig:communicationcost}(b).
\normalsize
% END SECTION: appendices.tex

\FloatBarrier
\begingroup\small
\setlength{\bibsep}{0pt}
\bibliographystyle{tex/elsarticle-num}
\bibliography{tex/references}
\endgroup
\end{document}